%% file: ieee-template.tex
\documentclass[journal]{IEEEtran}

\usepackage{cite}
\ifCLASSINFOpdf
  \usepackage{graphicx}
\else
  \usepackage{graphicx}
\fi
\usepackage{amsmath}
\usepackage[utf8]{inputenc}
\usepackage{amsfonts}
\usepackage{multirow}
\usepackage{booktabs}
\usepackage{algorithm}
\usepackage{algpseudocode}
\floatname{algorithm}{Algorithm}
\usepackage{subcaption}

\begin{document}

\title{SC-DeepLoc: Single Cell Deep Localization Using Multiple Beam Timing Signature}

\author{Hyunhee~Lee,~Seongae~Kang,~\IEEEmembership{Student~Member,~IEEE,}~Hyejin~Shin,~Ohyun~Jo,~\IEEEmembership{Member,~IEEE,}~and~Juyeop~Kim,~\IEEEmembership{Member,~IEEE}%
\thanks{H. Lee and S. Kang contributed equally to this work as co-first authors. J. Kim and O. Jo are co-corresponding authors.}%
\thanks{H. Lee, H. Shin, and J. Kim are with the Department of Electronics Engineering, Sookmyung Women's University, Seoul 04310, South Korea (e-mail: fox111624@sookmyung.ac.kr; shj312@sookmyung.ac.kr; jykim@sookmyung.ac.kr).}%
\thanks{S. Kang and O. Jo are with the Department of Computer Science, Chungbuk National University, Cheongju, South Korea (e-mail: kseongae@chungbuk.ac.kr; ohyunjo@chungbuk.ac.kr).}%
}

\markboth{Submission}{}
\maketitle

\begin{abstract}
Recent cellular networks offer ubiquitous infrastructure for localization, yet turning them into practical positioning services remains challenging.
Conventional time- and angle-based approaches typically require measurements from multiple spatially distributed base stations, while fingerprinting-based approaches are vulnerable to time-varying channel conditions that can render learned fingerprints stale.
We present SC-DeepLoc, a single-cell, time-adaptive localization system that exploits the multi-beam structure already available in commercial 5G NR networks.
SC-DeepLoc introduces a Multiple Beam Timing Signature (MBTS), constructed from pairwise timing differences among Synchronization Signal Blocks (SSBs) transmitted by a single base station.
MBTS captures location-discriminative relative timing structure without requiring neighboring base stations or inter-cell synchronization, and a DNN-based classifier maps the resulting signature to predefined reference locations.
To adapt to time-varying channel conditions, SC-DeepLoc updates its training set with recent MBTS samples under a bounded training-data budget and periodically retrains its model.
The field experiments on a softwarized modem testbed reveal substantial cross-day distribution shifts and show that a relatively small amount of recent data is sufficient for effective adaptation.
The results further demonstrate that SC-DeepLoc maintains over 90\% localization accuracy at all evaluated locations and that commercial 5G can support practical single-cell localization.
\end{abstract}


\IEEEpeerreviewmaketitle

\input{1_Introduction}
\input{2_SystemModel}
\input{3_ModelDesign}
\input{5_ParticalEvaluation}
\input{6_Performance}
\input{7_Conclusion}

\ifCLASSOPTIONcaptionsoff
  \newpage
\fi

\bibliographystyle{IEEEtran}

\bibliography{reference}

\begin{IEEEbiographynophoto}{Hyunhee Lee}
received the B.S. degree in electronics engineering from Sookmyung Women's University, Seoul, South Korea, in 2026, where she is currently pursuing the M.S. degree. Her research interests include signal processing, wireless localization, channel estimation, and software-defined modems for 5G and 6G systems.
\end{IEEEbiographynophoto}

\begin{IEEEbiographynophoto}{Seongae Kang}
(Student Member, IEEE) received the B.S. degree in computer science from Chungbuk National University, Cheongju, South Korea, in 2025, where she is currently pursuing the M.S. degree in computer science. She is currently with the Information Systems Laboratory, Chungbuk National University. Her research interests include signal processing, machine learning, and multimodal learning.
\end{IEEEbiographynophoto}

\begin{IEEEbiographynophoto}{Hyejin Shin}
received the B.S. and M.S. degree in electrical engineering from Sookmyung Women's University, Seoul, Korea, in 2023 and 2026. Her research interests include signal processing, software modem development, and wireless positioning.
\end{IEEEbiographynophoto}

\begin{IEEEbiographynophoto}{Ohyun Jo}
(Member, IEEE) received the B.S., M.S., and Ph.D. degrees in electrical engineering from the Korea Advanced Institute of Science and Technology, Daejeon, South Korea, in 2005, 2007, and 2011, respectively. He is currently an Associate Professor with the Department of Computer Science, Chungbuk National University, Cheongju, South Korea. From April 2011 to February 2016, he was with the Samsung Electronics in charge of research and development for future wireless communication systems, applications, and services. From March 2016 to July 2017, he was a Senior Researcher with Electronics and Telecommunications Research Institute and from August 2017 to February 2018, he was an Assistant Professor with the Department of Electrical Engineering, Korea Military Academy. He has authored and coauthored more than 90 papers, and holds more than 170 registered and filed patents. During his appointment with Samsung, he was the recipient of numerous recognitions, including the Gold Prize in Samsung Annual Award, Most Creative Researcher of the Year Award, Best Mentoring Award, Major R\&D Achievement Award, and Best Improvement of Organization Culture Award. His research interests include machine learning applications, next generation mobile communication systems, military communications, Internet of Things, future wireless solutions/applications/services, and embedded communications ASIC design.
\end{IEEEbiographynophoto}

\begin{IEEEbiographynophoto}{Juyeop Kim}
(Member, IEEE) received the B.S. and Ph.D. degrees in electrical engineering from the Korea Advanced Institute of Science and Technology (KAIST), Daejeon, South Korea, in 2004 and 2010, respectively. He is currently an Associate Professor with the Department of Electronics Engineering, Sookmyung Women's University, Seoul, South Korea. From 2010 to 2011, he was with KAIST Institute IT Convergence Research Center in charge of research for 5G cellular system. From 2011 to 2013, he was with Samsung Electronics in charge of development and commercialization for 2G/3G/4G multimode mobile modem solution. From 2014 to 2018, he was with the Korea Railroad Research Institute in charge of research and development for LTE-Railway (LTE-R), Public Safety LTE (PS-LTE) and railway IoT solutions. His current research interests include the applied wireless communications including mission critical communications, Internet of Things, and software-defined modems.
\end{IEEEbiographynophoto}

\end{document}

%% file: 1_Introduction.tex
\section{Introduction}



Localization services have become an integral part of everyday life, underpinning widely used applications such as digital maps, navigation, ride-hailing, and location-based recommendations.
This growing demand has been met by positioning technologies such as global navigation satellite systems (GNSS), which provide broad outdoor coverage, and ultra-wideband (UWB), which enables high-accuracy positioning in short-range and indoor environments.
Beyond end users, localization also presents an attractive business opportunity for telecommunication operators, who can offer it as a value-added service to create new revenue streams and increase their average revenue per user (ARPU).
Since 5G radio access networks (RANs) are already densely deployed, operators can leverage their existing infrastructure and communication signals to provide localization services without deploying dedicated positioning infrastructure, thereby limiting the additional capital expenditure (CAPEX) required.

Considerable research has investigated cellular-based localization, ranging from time-based measurements such as time difference of arrival (TDOA) and round-trip time (RTT) to angle-based approaches that exploit large-scale antenna arrays \cite{cellularLoc1, RTT1, 5GLoc0}.
Nevertheless, deploying such techniques in real-world cellular networks remains challenging, as many conventional approaches require measurements from multiple nearby base stations to geometrically determine User Equipment (UE) location (C1).
However, since cellular networks are primarily deployed to provide communication coverage while minimizing inter-cell interference, a UE may receive usable signals from only one or two base stations across much of the coverage area.
Consequently, conventional localization approaches that depend on multiple base stations may not be applicable in many mobility scenarios.

A second significant challenge (C2) to practical cellular-based localization is the time-varying nature of wireless channels.
Because electromagnetic waves propagate at the speed of light, estimating their time of arrival (TOA) or RTT requires extremely precise timing measurements.
However, the local oscillators at both the base station and the UE are not perfectly stable over time, which further limits the achievable timing accuracy.
In addition, extensive channel measurement studies have shown that wireless channels in commercial environments are affected by various time-varying factors, including moving objects and environmental changes in the surrounding environment.
Estimating a static location from such time-varying channels therefore requires time-adaptive processing, which is difficult to achieve using rule-based methods.

To relax the geometric requirement of C1, fingerprinting-based approaches have been considered.
These approaches estimate the UE location by matching signatures, such as received signal strength or channel state information, against a pre-constructed radio map.
In addition, artificial intelligence (AI) has increasingly been applied to improve the robustness of such signatures against the time-varying channel conditions associated with C2.
Nevertheless, these approaches remain largely tied to conventional measurement types, leaving the multi-beam structure inherent to 5G systems underexplored as a localization signature.

Motivated by these limitations, practical cellular-based localization should employ a signature that can be reliably and uniquely extracted from a single base station, together with an adaptively trained deep neural network (DNN) model that remains robust to the time-varying nature of wireless channels; the multi-beam structure inherent to 5G systems offers a promising yet unexplored opportunity to construct such a signature.
In this paper, we propose Single Cell Deep Localization (SC-DeepLoc), a novel cellular-based localization concept with underlying algorithms designed to satisfy these requirements.
SC-DeepLoc employs the Multiple Beam Timing Signature (MBTS), extracted from multiple beams of a single base station, as its input feature, thereby eliminating the need for multiple neighboring base stations.
SC-DeepLoc periodically retrains the model using newly collected MBTS 
samples, thereby managing the model life cycle and accommodating the 
time-varying nature of the wireless channel. We frame the localization 
task as discrete-location recognition, in which the system 
identifies the UE's location among a finite set of predefined reference 
locations.

In summary, this paper makes the following contributions:
\begin{itemize}
    \item We identify two fundamental obstacles to practical cellular-based localization: the geometric requirement for multiple measurement points in conventional trilateration (C1) and the time-varying nature of wireless channels (C2).
    \item We propose to measure the MBTS, a novel single-cell signature that eliminates the dependence on multiple neighboring base stations.
    \item We design SC-DeepLoc, an adaptively trained DNN-based localization  system built on MBTS that employs a bounded-budget FIFO update  strategy to remain robust to time-varying wireless channels.
    \item We implement SC-DeepLoc on a real-time testbed and evaluate its performance through commercial network experiments.
\end{itemize}

\section{Related Work}

\subsection{Time-Based Localization}

Time-based measurements have long served as one of the principal sources of information for cellular-based localization \cite{cellularLoc0}.
A representative time-based technique is TDOA, in which the location of a UE is estimated from differences in the measured TOAs of positioning reference signals (PRSs) transmitted by multiple base stations \cite{cellularLoc1}.
This approach avoids the need for absolute time synchronization between the UE and the network, although sufficiently accurate synchronization among the participating base stations remains essential.
These time-based approaches have been further advanced through enhanced PRS designs, wider signal bandwidths, and support for both downlink and uplink measurements \cite{cellularLoc2, cellularLoc3, cellularLoc4}.
In particular, downlink TDOA has been extensively studied as a fundamental 5G localization technique, with its achievable accuracy evaluated under realistic channel and deployment conditions \cite{cellularLoc5, cellularLoc6, cellularLoc7}.

Despite these advances, the reliability of TOA-based localization remains strongly dependent on the accuracy of TOA estimation.
Non-line-of-sight (NLOS) propagation can delay the first detectable signal path, thereby introducing a positive bias into the estimated TOA.
Various localization and NLOS-mitigation algorithms have consequently been developed to address this problem \cite{ToaNlos0}.
In addition, imperfect synchronization among base stations introduces clock-dependent biases that directly contaminate TOA measurements.
The effects of base-station clock offsets on cellular-based localization have been analyzed from this perspective \cite{ToaNlos1}, while joint localization and synchronization methods have been proposed to improve localization accuracy in imperfectly synchronized networks \cite{ToaNlos2, ToaNlos3}.
More recently, receiver designs have been investigated for opportunistic localization using synchronization and broadcast signals transmitted by existing 5G systems \cite{ToaNlos4, ToaNlos5, ToaNlos6}.
Collectively, these studies demonstrate the potential of TOA-based localization, while also indicating that reliably extracting arrival-time information under limited bandwidth, NLOS propagation, multipath interference, and inter-cell timing errors remains a fundamental challenge.

To avoid this synchronization requirement, RTT has been widely considered because of its key advantage of eliminating the need for precise synchronization among base stations \cite{RTT1}.
The Rx-Tx time differences measured by the UE and multiple base stations are subsequently combined at a central location server to estimate the UE location.
Building on this concept, the location and orientation error bounds of two-way localization protocols have been analyzed for 5G systems, showing that RTT-based schemes can outperform conventional one-way localization, particularly under imperfect network synchronization \cite{RTT2}.
More recently, a novel RTT estimation method that circumvents the need to report timing measurements has been proposed and validated on a real-world 5G testbed, achieving meter-level ranging accuracy even under low signal-to-noise ratio (SNR) conditions \cite{RTT6}.
The corresponding open-source implementation and experimental methodology have been further presented in a companion work \cite{RTT7}.
Nevertheless, RTT-based localization still requires accurate two-way timestamp exchanges between the UE and multiple base stations, and its achievable accuracy remains sensitive to Rx-Tx timing calibration errors and processing delays introduced at both ends.

\subsection{Angle-Based Localization}

Angle-of-arrival (AoA)-based localization has also been extensively investigated in 5G systems, leveraging the large-scale antenna arrays and directional beams inherent to mmWave transmission \cite{5GLoc0}.
The theoretical performance limits of AoA-based single-anchor position and orientation estimation using large-scale antenna arrays have been established \cite{AoA0,AoA1}.
Building on these bounds, early system-level studies demonstrated the feasibility of AoA-based positioning and location-aware beamforming in dense 5G networks and high-speed train scenarios \cite{AoA2,AoA3}.
Subsequent works extended this concept to multi-beam fusion by jointly exploiting TDOA and angle measurements at the base station or by aggregating multiple beam measurements from a single base station \cite{AoA4,AoA5,AoA6,AoA7}.
More recently, several studies have experimentally validated AoA-based localization using commercial 5G NR signals, including mmWave positioning and beam-switching-based joint DOA/TOA acquisition and tracking in outdoor environments \cite{AoA8,AoA9,AoA10}.
Field measurement campaigns have further characterized multipath-induced AoA estimation errors \cite{AoA11}, while single-antenna localization has been explored as a lower-complexity alternative that avoids the need for large antenna arrays \cite{AoA12}.
Despite these advances, AoA-based localization fundamentally relies on large-scale antenna arrays or extensive beam sweeping, and its accuracy remains highly vulnerable to angular estimation errors and NLOS propagation.

\subsection{Fingerprinting-Based Localization}

Fingerprinting is an alternative approach that estimates the UE location by matching a signature extracted from the received signal against a pre-constructed radio map, without requiring multiple base stations.
Early studies employed received signal strength as the signature \cite{Fingerprint3, Fingerprint4}.
In contrast, recent studies have exploited channel state information as a finer-grained alternative that provides a more distinctive signature for each position \cite{Fingerprint0, Fingerprint1, Fingerprint2}.
Despite this shift toward richer signatures, fingerprinting-based localization remains fundamentally dependent on a pre-constructed radio map.
Its accuracy is highly susceptible to environmental changes and device heterogeneity.
The associated overhead of labeled-data collection further limits its stability and scalability for practical deployment by telecommunication operators.

\subsection{AI-Based Localization}
The time-varying nature of wireless channels is difficult to capture using rule-based processing, motivating the use of AI, particularly DNNs, for cellular-based localization.
Beyond refining the fingerprinting signature itself, AI has been applied across diverse measurement types: DNN-, transfer-learning-, and Transformer-based methods have advanced fingerprinting \cite{Fingerprint0,Fingerprint1,Fingerprint2}; neural networks have been incorporated into TDOA-based localization pipelines to improve accuracy and robustness \cite{ML0,ML1}; and, more recently, deep learning models trained on synthetic or commercial 5G signals have enabled NLOS-aware and attention-based localization \cite{ML2,ML3}, reflecting a broader trend toward AI-driven cellular-based localization \cite{ML4}.
Nevertheless, these approaches remain largely based on conventional measurement types and have not yet explored richer signatures that exploit the multi-beam structure inherent to 5G systems.

%% file: 2_SystemModel.tex
\section{SC-DeepLoc System Overview}
\label{subsec:system_overview}

\begin{figure}[t]
    \centering
    \includegraphics[width=0.9\columnwidth]
    {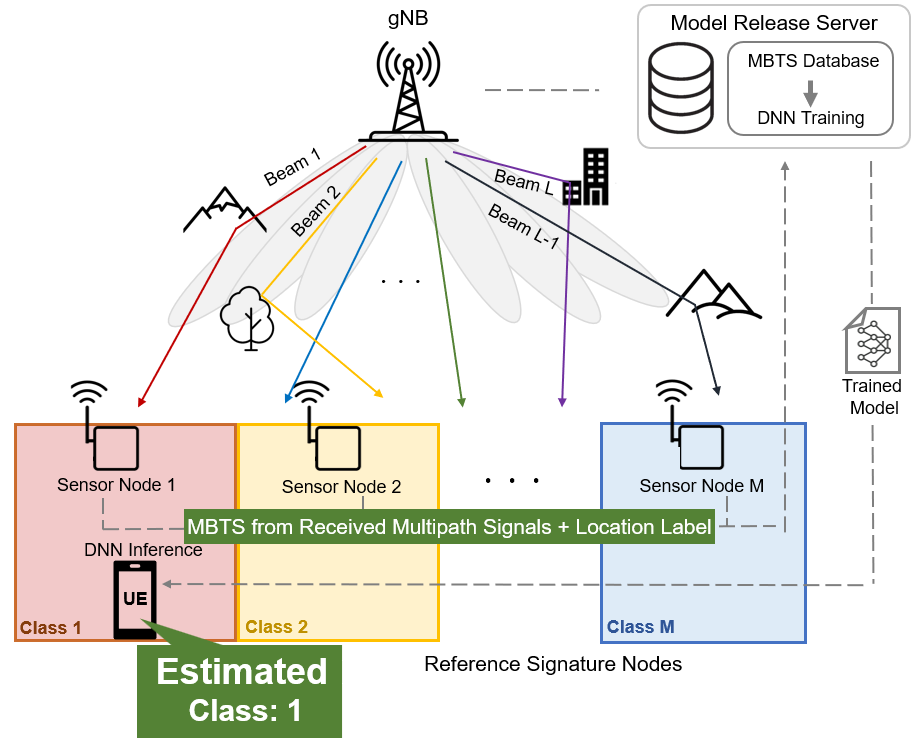}
    \caption{System architecture of SC-DeepLoc.}
    \label{fig:system_architecture}
\end{figure}

\begin{figure}[t]
    \centering
    \includegraphics[width=0.9\columnwidth]
    {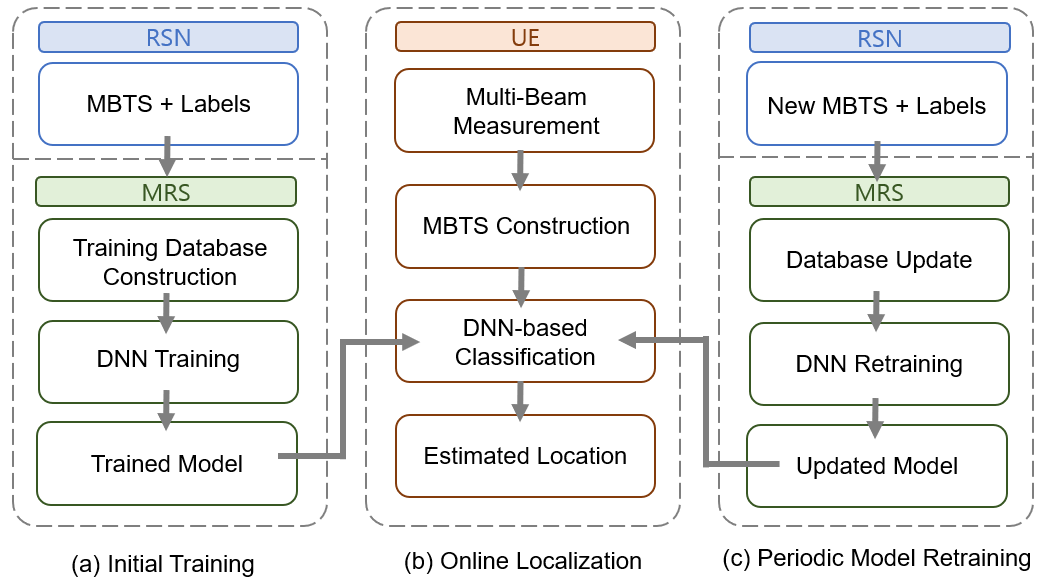}
    \caption{Operational workflow of SC-DeepLoc.}
    \label{fig:system_workflow}
\end{figure}

Fig.~\ref{fig:system_architecture} illustrates the architecture of the proposed localization system, which consists of reference signature nodes (RSNs), a model release server (MRS), a single gNodeB (gNB), and a UE.
The RSNs capture location-dependent characteristics, while the MRS distributes the trained model for location inference.
Within the coverage area of the gNB, each RSN receives $L$ beams and is deployed at one of the reference locations that the system aims to classify.
Each RSN continuously generates MBTS measurements for its location from the beam signals received from the gNB and delivers the resulting MBTS samples to the MRS.
The MRS trains a DNN-based classifier using the MBTS samples received from the RSNs and delivers the trained model to the UE.
Using the model received from the MRS, the UE classifies its location based on its own MBTS measurement.

Fig.~\ref{fig:system_workflow} illustrates the operational workflow, which comprises three phases: initial training, online localization, and periodic model retraining.
During the initial training phase, the gNB transmits Synchronization Signal Blocks (SSBs) over $L$ beams, while the RSNs collect the corresponding SSB measurements.
Each RSN estimates the TOA of each received beam and constructs an MBTS from the pairwise TDOA measurements between the beams.
The resulting MBTS samples are associated with their corresponding reference-location labels and transmitted to the MRS, where they are accumulated to form the training database.
Using the labeled MBTS dataset, the MRS trains the model to map each MBTS sample to one of the reference locations, with each reference location treated as a distinct class.

After the initial training phase, the trained model is distributed to the UE for online localization.
As the UE receives SSBs over $L$ beams from the gNB, it constructs an MBTS measurement using the same feature extraction procedure employed during the initial training phase.
The resulting MBTS measurement is then fed into the trained model, which classifies the UE's location as one of the reference locations.
SC-DeepLoc thereby enables the UE to perform localization using multi-beam measurements from a single gNB, without requiring measurements from multiple spatially distributed gNBs.

To address time variations in the wireless environment, SC-DeepLoc incorporates a periodic model update mechanism.
The RSNs continuously collect new MBTS measurements at their reference locations and transmit the resulting samples, together with their corresponding reference-location labels, to the MRS.
The MRS updates the training database with the newly received MBTS samples to reflect recent changes in the MBTS distribution.
The MRS periodically retrains the model using the updated training database and distributes the trained model to the UE.
This phase allows SC-DeepLoc to maintain an up-to-date model as the wireless environment evolves.

\subsection{Single-Cell MBTS Generation}
\label{subsec:mbts_construction}

A key aspect of SC-DeepLoc is the use of MBTS as an input representation for localization.
SC-DeepLoc treats MBTS as a location-discriminative representation constructed from the relative timing relationships among multiple SSB beams from a single gNB.
Rather than treating individual timing measurements as geometric ranging observations, MBTS captures the collective timing pattern across the beams as a localization signature.
The directional transmission of the beams creates distinct interactions with the surrounding propagation environment.
Although the beams originate from the same gNB, reflections, blockage, and multipath propagation can affect their received timing characteristics differently across transmission directions.
The resulting inter-beam timing relationships can therefore exhibit location-dependent characteristics.

The MBTS is constructed from $L$ SSBs transmitted over $L$ beams.
For each received beam, the TOA is estimated using a timing estimation method based on the primary synchronization signal (PSS) and demodulation reference signal (DMRS)~\cite{youn2026xai-driven-714}.
The TOA of the $k$-th beam consists of the Integer TOA (ITOA), denoted by $\hat{t}_k$, obtained from PSS correlation, and the Residual TOA (RTOA), denoted by $\epsilon_k$, estimated from the channel frequency response (CFR) derived from the DMRS.
The ITOA provides a coarse timing estimate at the sampling resolution, while the RTOA refines this estimate to sub-sample resolution.
The beam-wise TOA, denoted by $\tau_k$, is given as follows:
\begin{equation}
\tau_k
=
\hat{t}_k + \epsilon_k,
\qquad
k=1,\ldots,L.
\label{eq:beam_TOA}
\end{equation}

In practice, the measured TOA $\tau_k$ in~\eqref{eq:beam_TOA} contains both the propagation delay $\tau_k^{\mathrm{path}}$ and a UE clock offset $\delta_{\mathrm{UE}}$ common to all beams, i.e., $\tau_k = \tau_k^{\mathrm{path}} + \delta_{\mathrm{UE}}$. Since $\delta_{\mathrm{UE}}$ is identical for all beams, it cancels in the inter-beam TDOA, requiring no inter-cell synchronization. The relative timing relationship between the $i$-th and $j$-th beams is represented by the inter-beam TDOA, denoted by $\Delta\tau_{i,j}$, 
as follows:
\begin{equation}
\Delta\tau_{i,j}
=
\tau_i-\tau_j,
\qquad
1 \leq i < j \leq L.
\label{eq:interbeam_tdoa}
\end{equation}
Collecting the pairwise inter-beam TDOAs yields an MBTS sample, denoted by $\mathbf{x}_{\mathrm{MBTS}}$, as follows:
\begin{equation}
\mathbf{x}_{\mathrm{MBTS}}
=
[
\Delta\tau_{1,2},
\Delta\tau_{1,3},
\ldots,
\Delta\tau_{L-1,L}
]^T.
\label{eq:mbts}
\end{equation}
For $L$ received beams, each MBTS sample contains $N_{\mathrm{MBTS}} = \frac{L(L-1)}{2}$ pairwise timing features.
Using all available beam pairs avoids dependence on a particular reference beam and preserves the relative timing structure of the multi-beam observation.

\begin{figure}[t]
    \centering
    \includegraphics[width=0.75\columnwidth]{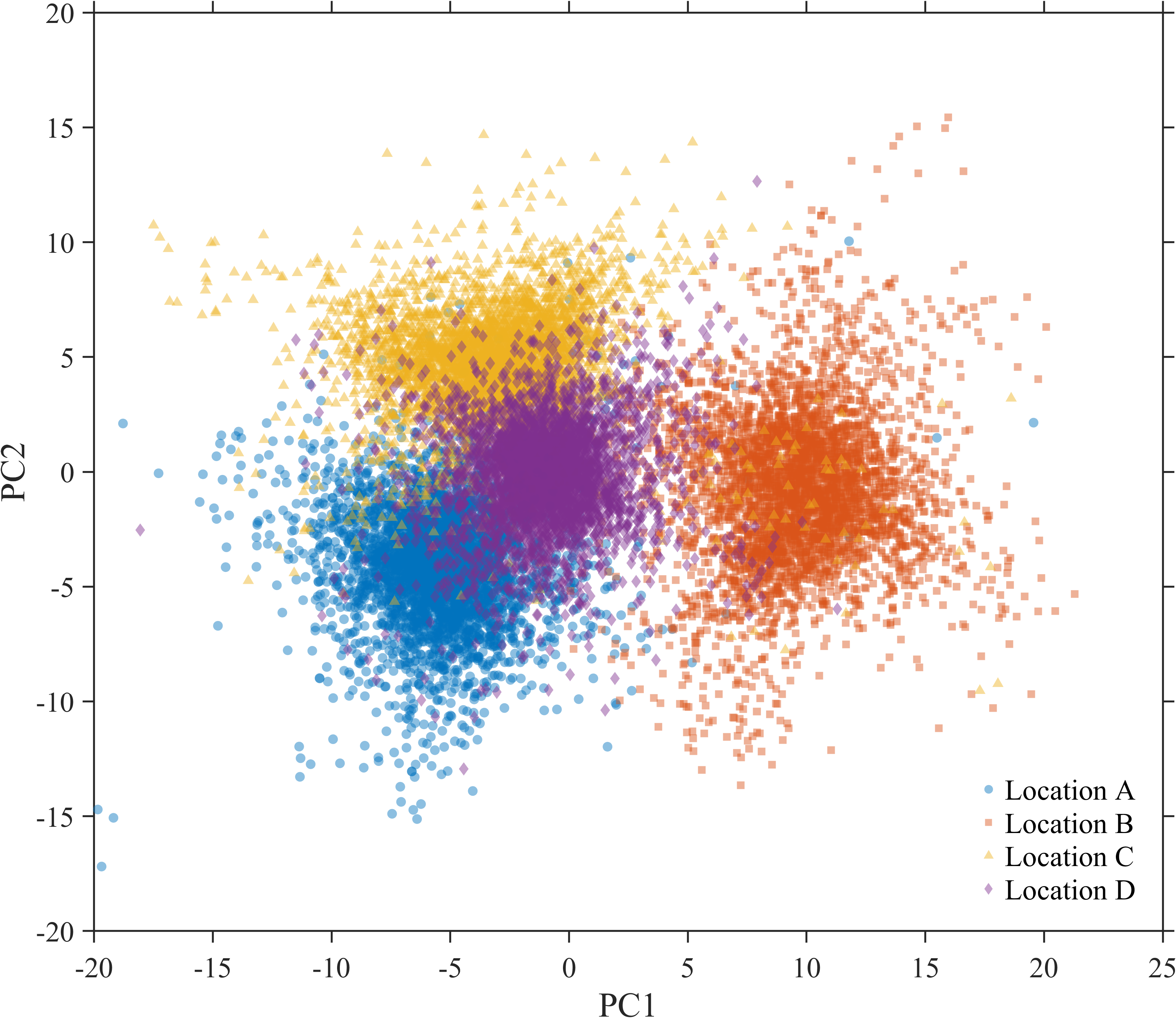}
    \caption{PCA projection of 16,000 MBTS samples collected at four reference locations.}
    \label{fig:mbts_pca}
\end{figure}

The location-dependent characteristics of MBTS are also evident in the measured data.
Fig.~\ref{fig:mbts_pca} shows a two-dimensional principal component analysis (PCA) projection of 16,000 MBTS samples collected at four reference locations, with 4,000 samples per location.
Although all measurements are obtained from the same serving gNB, the projected MBTS samples exhibit distinct distributional patterns across locations.

This observation indicates that the inter-beam timing relationships can serve as a discriminative signature for distinguishing reference locations.
Unlike conventional TDOA localization, which forms timing differences across spatially distributed gNBs for geometric location estimation, MBTS forms timing differences among multiple beams transmitted by a single gNB and uses the resulting relative timing structure as a location signature.
Consequently, SC-DeepLoc can construct a location-discriminative timing signature using only the serving gNB, thereby eliminating dependence on multiple neighboring gNBs and enabling single-cell localization.

%% file: 3_ModelDesign.tex
\section{SC-DeepLoc Inference Procedure}

\subsection{DNN-based Classifier Optimization for MBTS} 
\label{modelOptimize}

\begin{figure}[t]
    \centering

    \begin{subfigure}[t]{0.32\columnwidth}
        \centering
        \includegraphics[width=\linewidth]{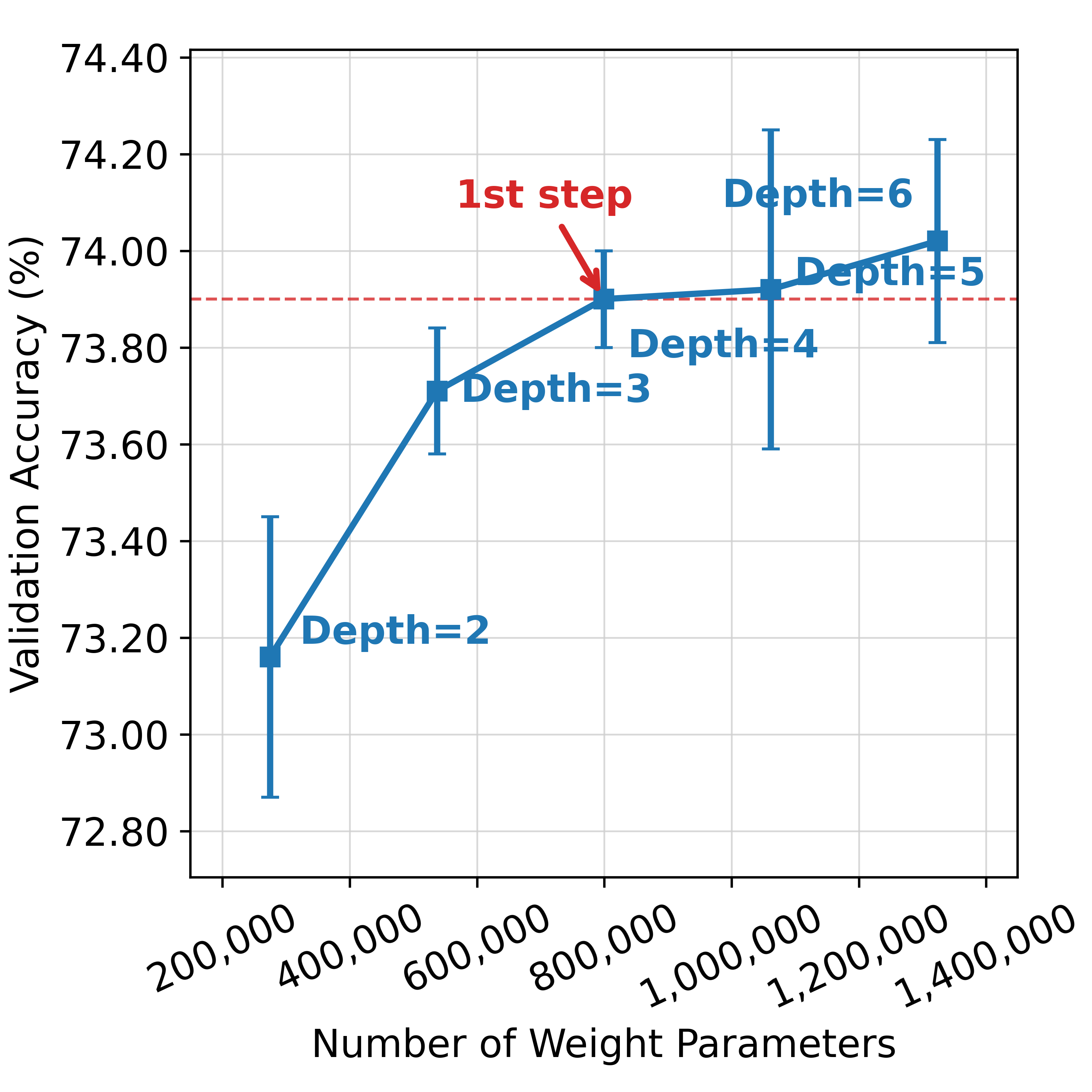}
        \caption{}
        \label{fig:depth_refinement}
    \end{subfigure}
    \hfill
    \begin{subfigure}[t]{0.32\columnwidth}
        \centering
        \includegraphics[width=\linewidth]{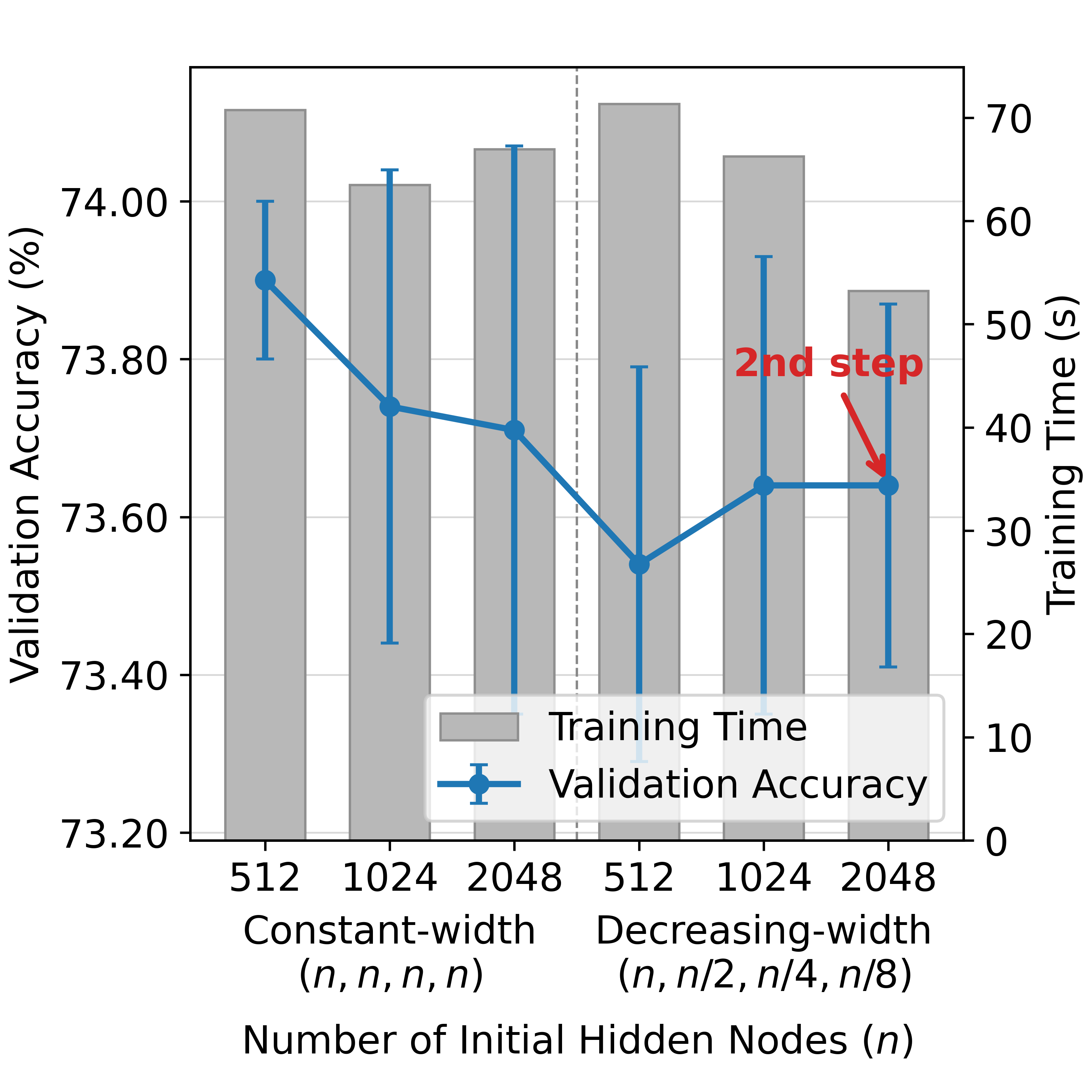}
        \caption{}
        \label{fig:node_refinement}
    \end{subfigure}
    \hfill
    \begin{subfigure}[t]{0.32\columnwidth}
        \centering
        \includegraphics[width=\linewidth]{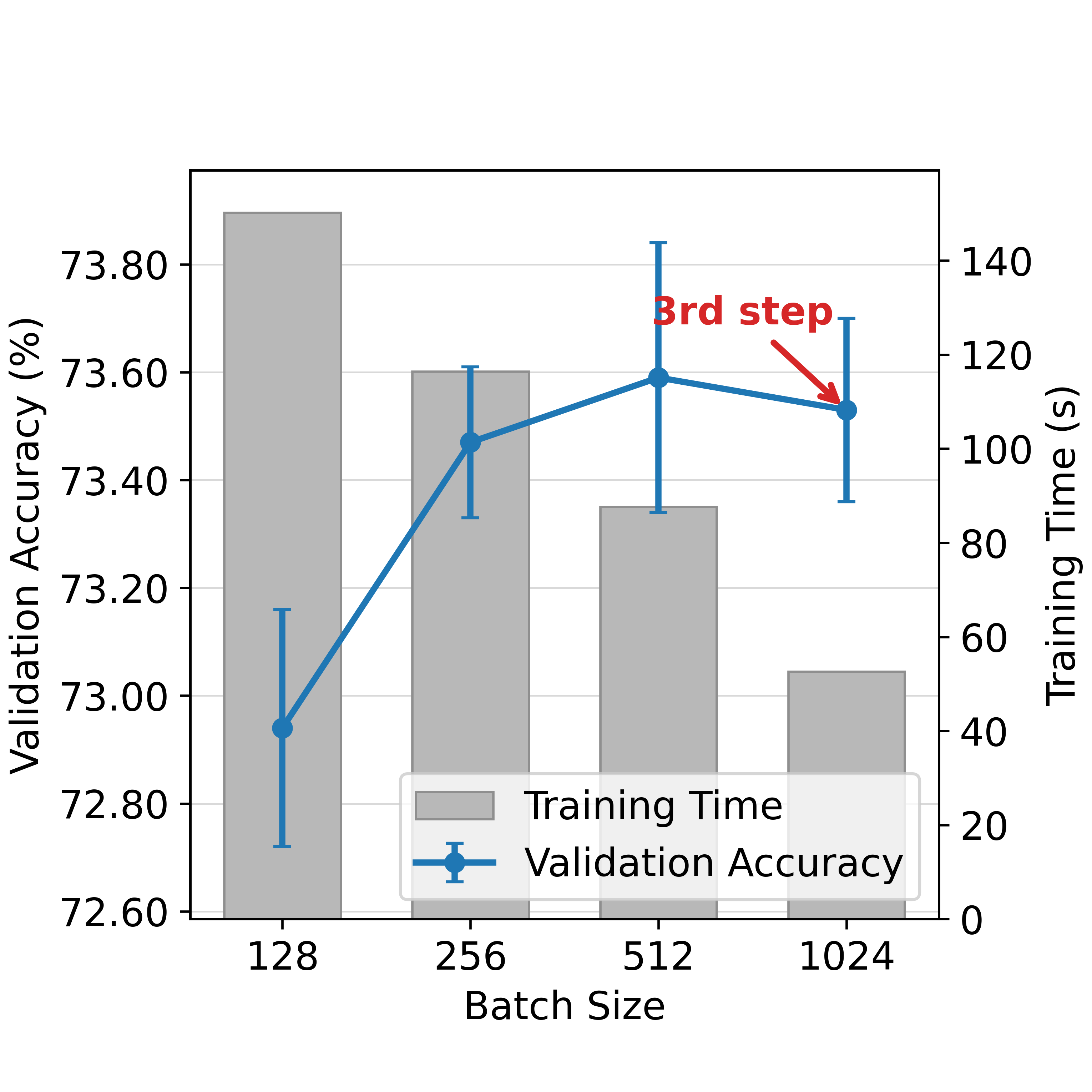}
        \caption{}
        \label{fig:batch_refinement}
    \end{subfigure}

    \vspace{-2mm}
    \caption{Sequential refinement of the model architecture for MBTS-based localization:
    (a) network depth,
    (b) hidden-layer configuration, and
    (c) batch size.}
    \label{fig:dnn_model_optimization}
\end{figure}

The localization accuracy and computational efficiency of a DNN-based classifier depend on its network architecture and training configuration. Accordingly, the model architecture is sequentially refined in terms of network depth, hidden-layer configuration, and batch size. The refinement jointly considers validation accuracy and computational overhead, avoiding additional complexity when the corresponding accuracy improvement is marginal. For model refinement, the dataset is split into training and test sets at an 8:2 ratio, and 10\% of the training set is subsequently allocated as the validation set. The test set is reserved exclusively for final evaluation and is not used during the refinement process.

The model is refined through three sequential steps, with the configuration determined at each step retained for the subsequent refinement. First, the network depth is determined by evaluating architectures comprising two to six hidden layers, with 512 nodes in each layer.
As shown in Fig.~\ref{fig:dnn_model_optimization}(a), increasing the network depth from four to six layers improves the validation accuracy by only approximately 0.12 percentage points (pp), while requiring 65.6\% more parameters. Therefore, a network depth of four layers is selected based on the tradeoff between localization accuracy and model complexity.

Subsequently, the hidden-layer configuration is refined with the network depth fixed at four layers. As shown in Fig.~\ref{fig:dnn_model_optimization}(b), two types of hidden-layer configurations are considered: constant-width configurations, denoted by ($n$,$n$,$n$,$n$), and decreasing-width configurations, denoted by ($n$,$n$/2,$n$/4,$n$/8). 
Although the decreasing-width configuration with \(n=2{,}048\), corresponding to a hidden-node configuration of (2{,}048, 1{,}024, 512, 256), achieves slightly lower validation accuracy than the highest-performing configuration, it reduces the training time by approximately 17.5~s. 
Considering this accuracy--training efficiency tradeoff, the decreasing-width configuration with \(n=2{,}048\) is selected.

The final step adjusts the batch size, as shown in Fig.~\ref{fig:dnn_model_optimization}(c). Increasing the batch size from 512 to 1,024 results in only a 0.06 pp reduction in validation accuracy, while reducing the training time by approximately 35.09~s. Accordingly, a batch size of 1,024 is selected based on the tradeoff between localization accuracy and training efficiency.

The optimized model architecture consists of four hidden layers with 2,048, 1,024, 512, and 256 nodes, followed by an output layer with four nodes corresponding to the four location classes. ReLU activation and L2 weight regularization (\(\lambda=10^{-4}\)) are applied to the hidden layers, with a dropout rate of 0.1 applied after the first hidden layer. The output layer employs the softmax function to produce a probability distribution over the four location classes. The DNN-based classifier is trained using the Adam optimizer and sparse categorical cross-entropy loss with a batch size of 1,024. The maximum number of training epochs is set to 200, and early stopping is applied based on the validation loss with a patience of 10 epochs. This configuration is consistently used throughout the subsequent design and evaluation.

\subsection{MBTS Normalization}

The constructed MBTS samples are normalized to mitigate training instability caused by differences in the scales of TDOA features.
To determine an appropriate normalization method, we compare the localization accuracy of Min-Max, Z-score, L2, and Robust normalization using the DNN-based classifier described in Sec.~\ref{modelOptimize} under different training-set sizes.

\begin{figure}[t]
    \centering
    \includegraphics[width=0.75\columnwidth]{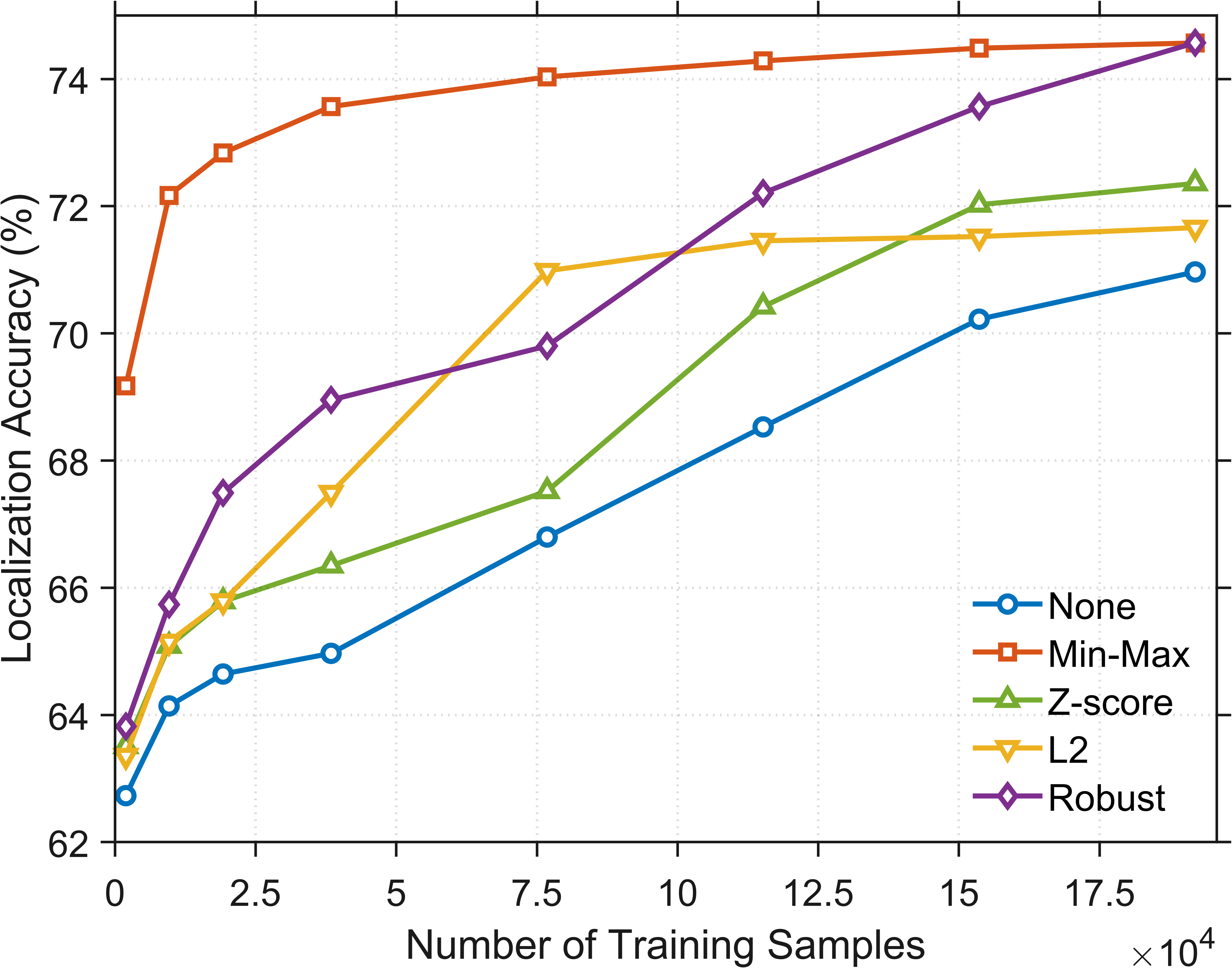}
    \caption{Localization accuracy under different normalization methods.}
    \label{fig:preprocessing}
\end{figure}

Fig.~\ref{fig:preprocessing} shows that Min-Max normalization achieves the best overall localization performance among the evaluated methods.
It independently scales each inter-beam timing feature using the feature-wise minimum and maximum values, preventing differences in feature magnitude from disproportionately affecting training while preserving the feature-wise structure of MBTS.
We therefore adopt Min-Max normalization for MBTS-based localization.

Each MBTS sample is normalized using the feature-wise minimum and maximum values obtained from the training dataset.
These values are determined by the MRS during training, treated as parameters of the trained model, and distributed to the UE to ensure a consistent input transformation between offline training and online localization.

\subsection{XAI-guided MBTS Feature Optimization}
MBTS comprises multiple inter-beam timing features derived from beam pairs, and their relevance to position prediction may vary.
While some features capture discriminative timing characteristics for localization, others may provide limited or redundant information. 
The presence of such features increases the input dimensionality and may introduce irrelevant information into the learning process, thereby limiting the effectiveness of the DNN-based classifier. 
XAI-guided feature optimization is consequently employed to identify informative MBTS features based on their contributions to the DNN-based classifier.

\begin{algorithm}[t]
\caption{XAI-guided MBTS feature optimization.}
\label{alg:xai-feature-optimization}
\begin{algorithmic}[1]

\Require Training samples 
$\{(\mathbf{x}^{i},y^{i})\}_{i=1}^{N}$,
number of MBTS features $p$, and number of selected features $K$

\Ensure Selected MBTS feature subset $F_K$

\State Train the DNN-based classifier using the full MBTS

\For{$i=1$ to $N$}
    \State Compute the SHAP decomposition:
    
    $f(\mathbf{x}^{i})
    =
    \phi_{0}
    +
    \sum_{j=1}^{p}
    \phi_{j}(\mathbf{x}^{i})$
\EndFor

\For{$j=1$ to $p$}
    \State Compute the global feature importance:
    
    $I_j
    =
    \dfrac{1}{N}
    \sum_{i=1}^{N}
    \left|
    \phi_j(\mathbf{x}^{i})
    \right|$
\EndFor

\State Rank the MBTS features: 

$I_{\pi(1)}
\ge
I_{\pi(2)}
\ge
\cdots
\ge
I_{\pi(p)}$

\State Select the top-$K$ MBTS features:

$F_K
=
\{\pi(1),\pi(2),\ldots,\pi(K)\}$

\State Retrain the DNN-based classifier using the MBTS features indexed by $F_K$

\State \Return Retrained DNN-based classifier

\end{algorithmic}
\end{algorithm}

As shown in Algorithm~\ref{alg:xai-feature-optimization}, the DNN-based classifier is first trained using the full MBTS.
SHapley Additive exPlanations (SHAP) is subsequently applied to quantify the contribution of each MBTS feature to the model prediction. 
For an MBTS sample $\mathbf{x}^{i}$, the model prediction is decomposed as:
\begin{equation}
f(\mathbf{x}^{i})
=
\phi_{0}
+
\sum_{j=1}^{p}
\phi_{j}
\left(
\mathbf{x}^{i}
\right),
\label{eq:shap_decomposition}
\end{equation}
where $p$ denotes the total number of MBTS features, $\phi_0$ denotes the baseline prediction, and $\phi_j(\mathbf{x}^{i})$ denotes the contribution of the $j$-th MBTS feature to the prediction for the $i$-th sample.

The global importance of each MBTS feature is then determined by averaging the absolute SHAP values over $N$ samples. 
For $j=1,\ldots,p$, the global importance and the selected feature subset are defined as:
\begin{equation}
I_j
=
\frac{1}{N}
\sum_{i=1}^{N}
\left|
\phi_j(\mathbf{x}^{i})
\right|,
\qquad
F_K
=
\left\{
\pi(1),\pi(2),\ldots,\pi(K)
\right\},
\label{eq:shap_selection}
\end{equation}
where $I_j$ represents the global importance of the $j$-th MBTS feature, and $\pi(\cdot)$ denotes the feature indices sorted in descending order of SHAP importance, such that $I_{\pi(1)} \ge I_{\pi(2)} \ge \cdots \ge I_{\pi(p)}$. $F_K$ denotes the subset containing the $K$ most important MBTS features.

The model is subsequently retrained using the selected feature subset, and the number of selected features $K$ is varied to determine an effective MBTS configuration. 
As summarized in Table~\ref{tab:xai_feature}, the optimized MBTS achieves improved localization performance compared with the full MBTS. 
In particular, retaining the 14 most informative features reduces the input dimensionality by 33.3\% while improving localization accuracy by 0.51 percentage points (pp). 
In contrast, reducing the feature set to 5 features results in a substantial degradation in accuracy, indicating that excessive feature removal may discard essential information for position estimation. 
These results suggest that selecting an appropriate number of informative features can mitigate the influence of less informative or redundant information.


\begin{table}[t]
\centering
\caption{Accuracy performance under XAI-based MBTS feature optimization.}
\label{tab:xai_feature}
\resizebox{\columnwidth}{!}{%
\begin{tabular}{c|c|c|c}
\hline
\textbf{\begin{tabular}{c}
$K$
\end{tabular}} &
\textbf{\begin{tabular}{c}
Feature \\
Reduction (\%)
\end{tabular}} &
\textbf{Accuracy (\%)} &
\textbf{\begin{tabular}{c}
Accuracy \\
Change (pp)
\end{tabular}} \\
\hline
21 (Full) & --    & 72.92 & -- \\
20        & 4.8  & 73.17 & +0.25 \\
17        & 19.0 & 73.08 & +0.16 \\
14        & \textbf{33.3} & \textbf{73.43} & \textbf{+0.51} \\
11        & \underline{47.6} & \underline{73.37} & \underline{+0.45} \\
5         & 76.2 & 68.61 & -4.31 \\
\hline
\end{tabular}%
}
\end{table}

%% file: 5_ParticalEvaluation.tex
\section{SC-DeepLoc System Optimization}

Wireless channel conditions vary over time with changes in the surrounding environment, causing MBTS measurements to shift even at a fixed location.
As a result, older MBTS samples may become less representative of current channel conditions, while individual MBTS measurements remain susceptible to short-term fluctuations.
Robust localization therefore requires adapting the trained model to time-varying wireless channels without incurring excessive data-collection or computational overhead.

\subsection{Time Variation of MBTS Measurements}
\label{subsec:temporal_variation}

\begin{figure}[t]
    \centering
    \includegraphics[width=0.9\columnwidth]{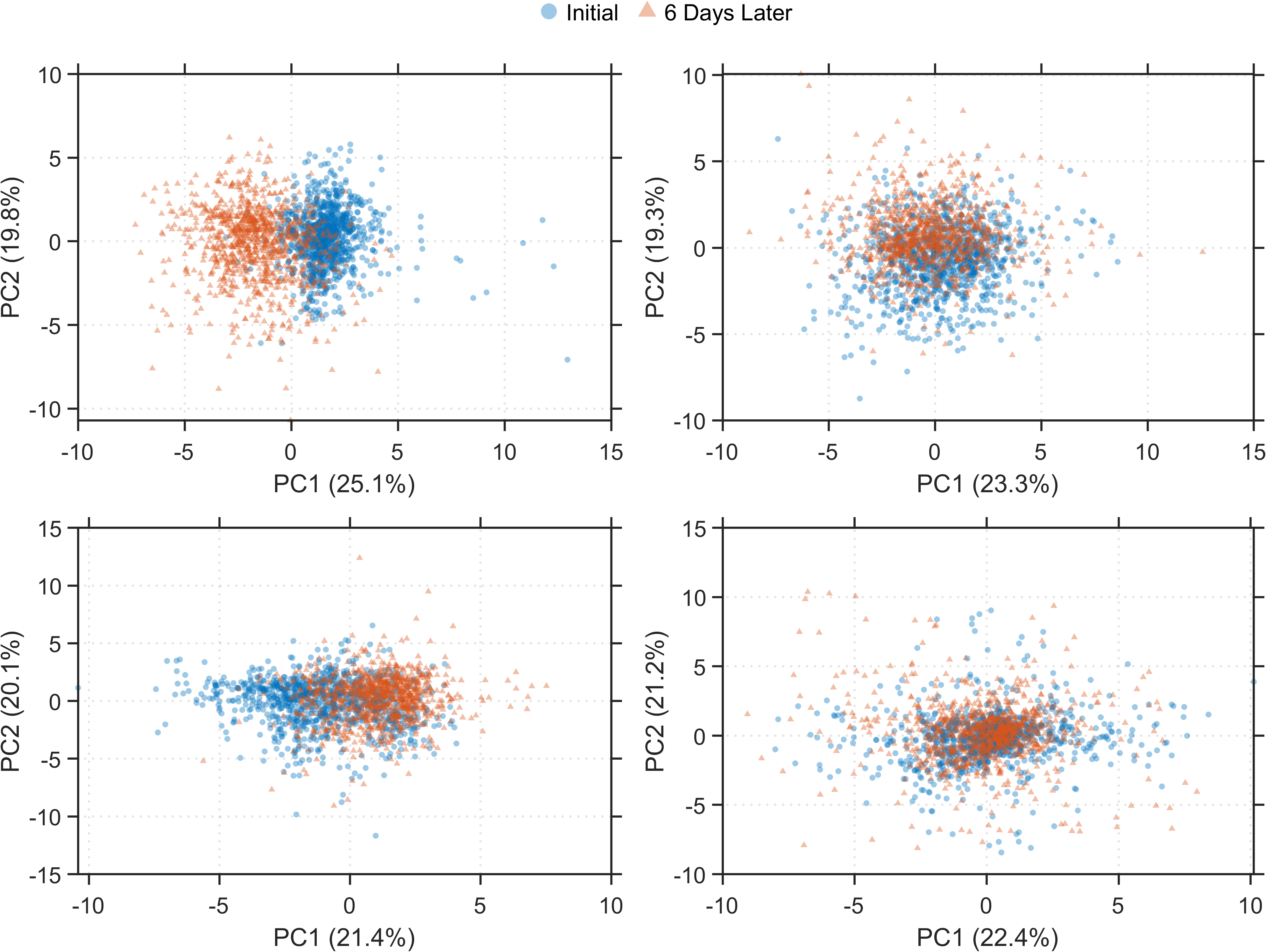}
    \centerline{\small (a)}
    \vspace{1mm}
    \includegraphics[width=0.7\columnwidth]{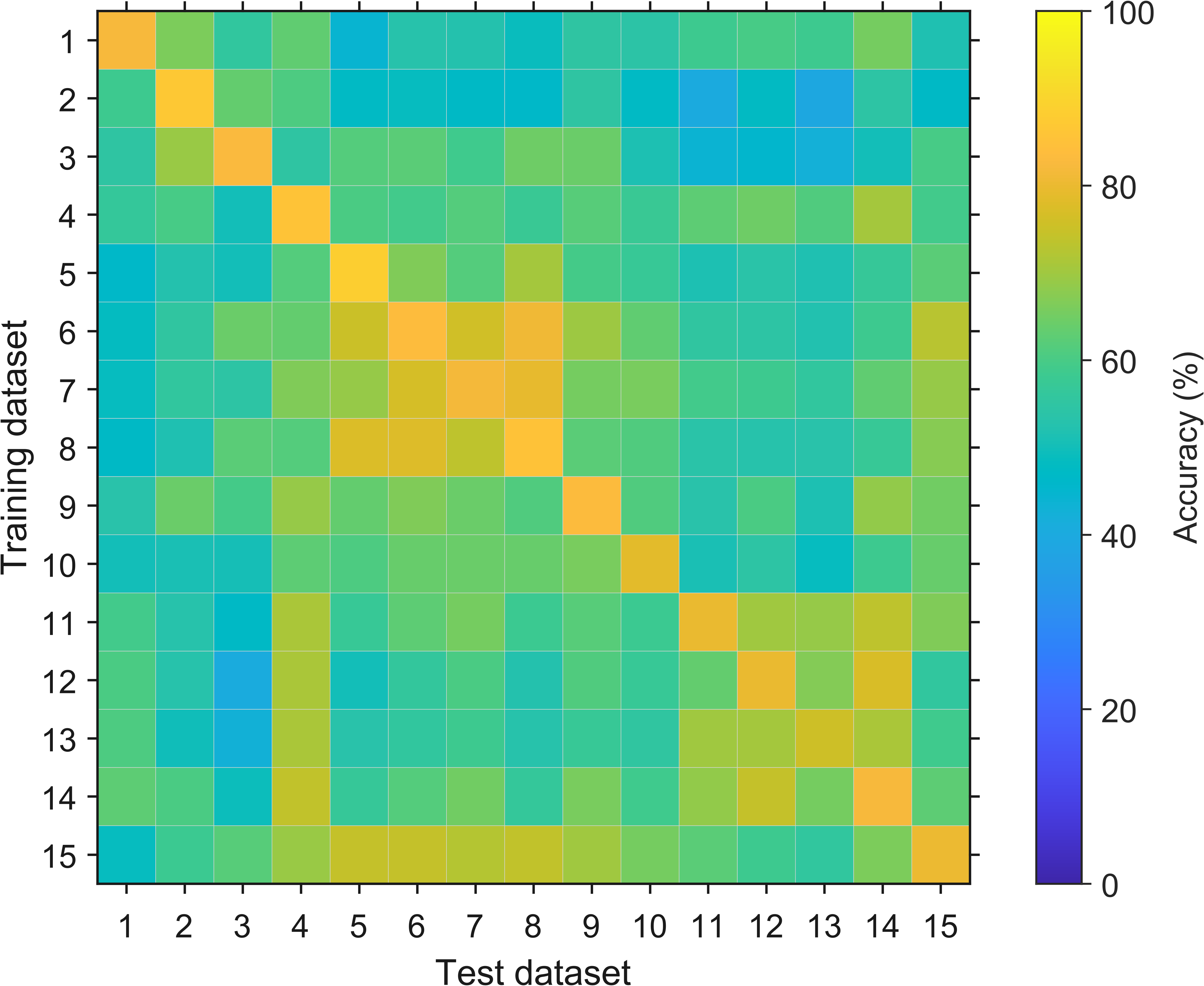}
    \centerline{\small (b)}
    \caption{Time variation of MBTS and its impact on localization performance. (a) PCA projections of MBTS measurements collected at four reference locations on the initial day and six days later. (b) Cross-day localization accuracy for models trained and tested using samples collected on different days.}
    \label{fig:temporal_variation}
\end{figure}

Changes in the surrounding environment can alter the beam propagation paths between the gNB and UE through multipath propagation, blockage, and reflection.
Because MBTS captures pairwise timing differences among $L$ beams, changes in their relative TOAs can shift the MBTS even at a fixed location.
The extent of this variation depends on how strongly the dominant propagation paths at each location are affected by environmental changes.

Fig.~\ref{fig:temporal_variation}(a) shows PCA projections of MBTS measurements collected at four reference locations on the initial measurement day and six days later.
The distributions remain relatively stable at some locations but shift noticeably at others, confirming that time variation in MBTS is location dependent.

These distribution shifts directly affect cross-day localization performance.
All day-specific models are trained using the same amount of data from the four reference locations with an 8:2 train--test split.
As shown in Fig.~\ref{fig:temporal_variation}(b), localization accuracy is generally highest when training and testing use data collected on the same day, whereas many cross-day combinations exhibit substantial degradation.
The degree of degradation also varies across day pairs, suggesting that localization performance depends more strongly on the mismatch between training and inference conditions than on the elapsed time between measurement days.

\subsection{Target-Day Adaptation}

The observed shifts in the MBTS distribution suggest that a model trained only on historical data may not adequately represent the current MBTS distribution.
Incorporating recent samples into the training set can reduce this mismatch without requiring a completely new training dataset.
However, acquiring such recent samples requires additional data collection at the reference locations.
To isolate the effect of data recency, we keep the total training-set size fixed across all configurations and replace historical samples with an equal number of target-day samples.

\begin{figure}[t]
    \centering
    \includegraphics[width=0.75\columnwidth]{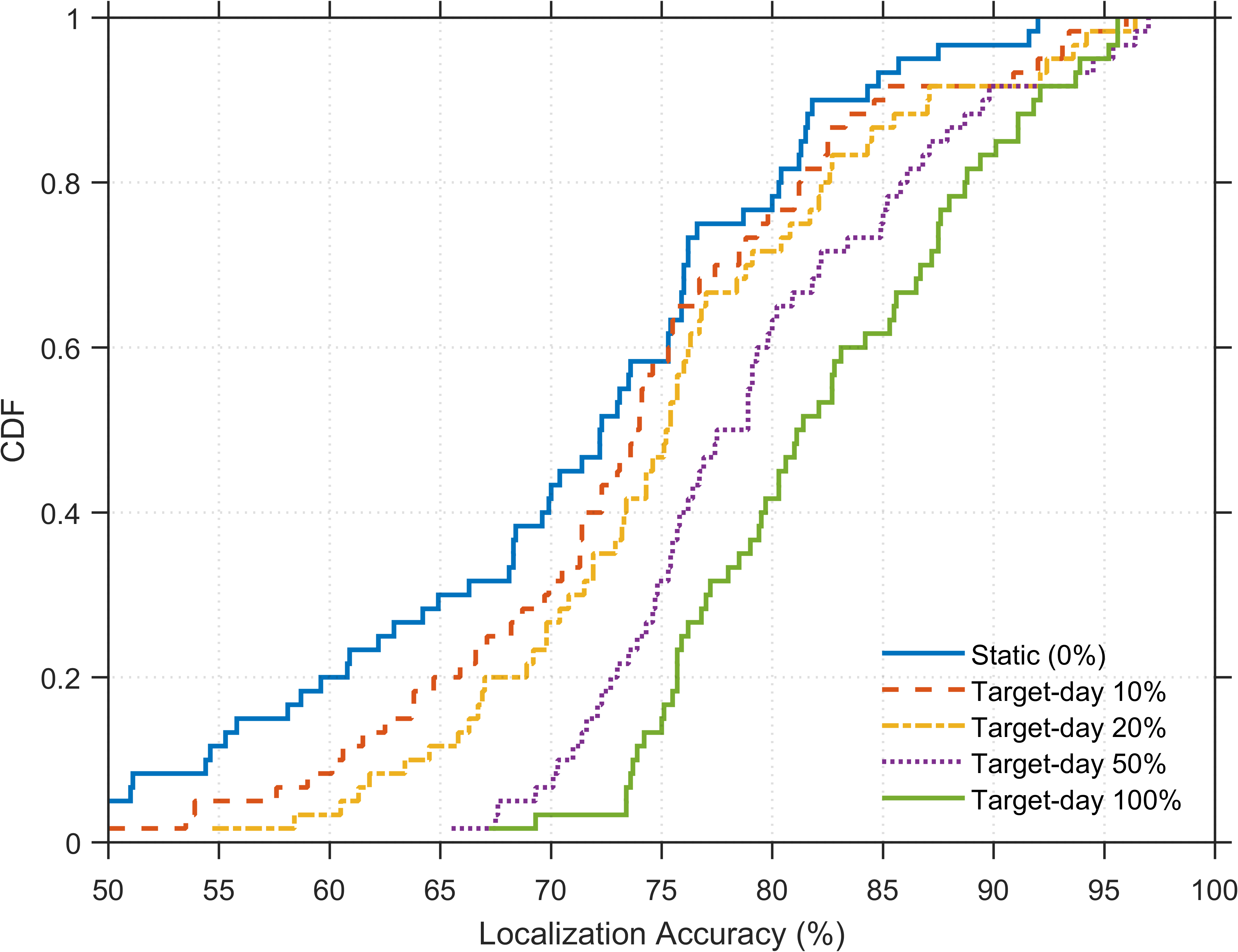}
    \vspace{-1mm}
    \caption{Target-day adaptation under a fixed training-data budget.
    CDF of localization accuracy across 60 location--day cases
    (15 days $\times$ 4 locations).}
    \label{fig:target_day_adaptation}
\end{figure}

\begin{table}[t]
\centering
\caption{Localization accuracy versus target-day data.}
\label{tab:target_day_ratio}
\begin{tabular}{cccc}
\toprule
\textbf{Target-Day} &
\textbf{Accuracy} &
\textbf{Incremental} &
\textbf{Gain per} \\
\textbf{Ratio} &
&
\textbf{Gain} &
\textbf{10\%} \\
\midrule
0\%   & 70.01\% & --       & --       \\
10\%  & 73.41\% & +3.40 pp & +3.40 pp \\
20\%  & 75.42\% & +2.01 pp & +2.01 pp \\
50\%  & 79.29\% & +3.87 pp & +1.29 pp \\
100\% & 82.26\% & +2.97 pp & +0.59 pp \\
\bottomrule
\end{tabular}
\end{table}

Fig.~\ref{fig:target_day_adaptation} shows the CDF of localization accuracy across 60 location--day cases for different target-day ratios.
The distributions shift toward higher accuracy as the fraction of target-day samples increases.
Consistent with this trend, Table~\ref{tab:target_day_ratio} shows that localization accuracy increases from 70.01\% with no target-day samples to 82.26\% when the training set consists entirely of target-day samples.
These results indicate that incorporating recent samples mitigates localization degradation caused by time variations in MBTS.

The improvement, however, exhibits diminishing returns as the target-day ratio increases.
Replacing 10\% of the historical samples with target-day samples improves localization accuracy by 3.40 pp, while increasing the ratio from 10\% to 20\% provides an additional 2.01 pp.
The gain per additional 10\% then decreases to 1.29 pp and 0.59 pp over the 20--50\% and 50--100\% ranges, respectively.
Thus, a relatively small fraction of recent samples captures a substantial portion of the adaptation gain, while further replacement yields progressively smaller improvements.
Although fully replacing the training set achieves the highest accuracy, partially refreshing it provides substantial gains with considerably lower data-collection overhead.

\subsection{Retraining Dataset Size}
\label{subsec:training_data_requirements}

\begin{figure}[t]
    \centering
    \begin{minipage}[t]{0.49\columnwidth}
        \centering
        \includegraphics[width=\linewidth]{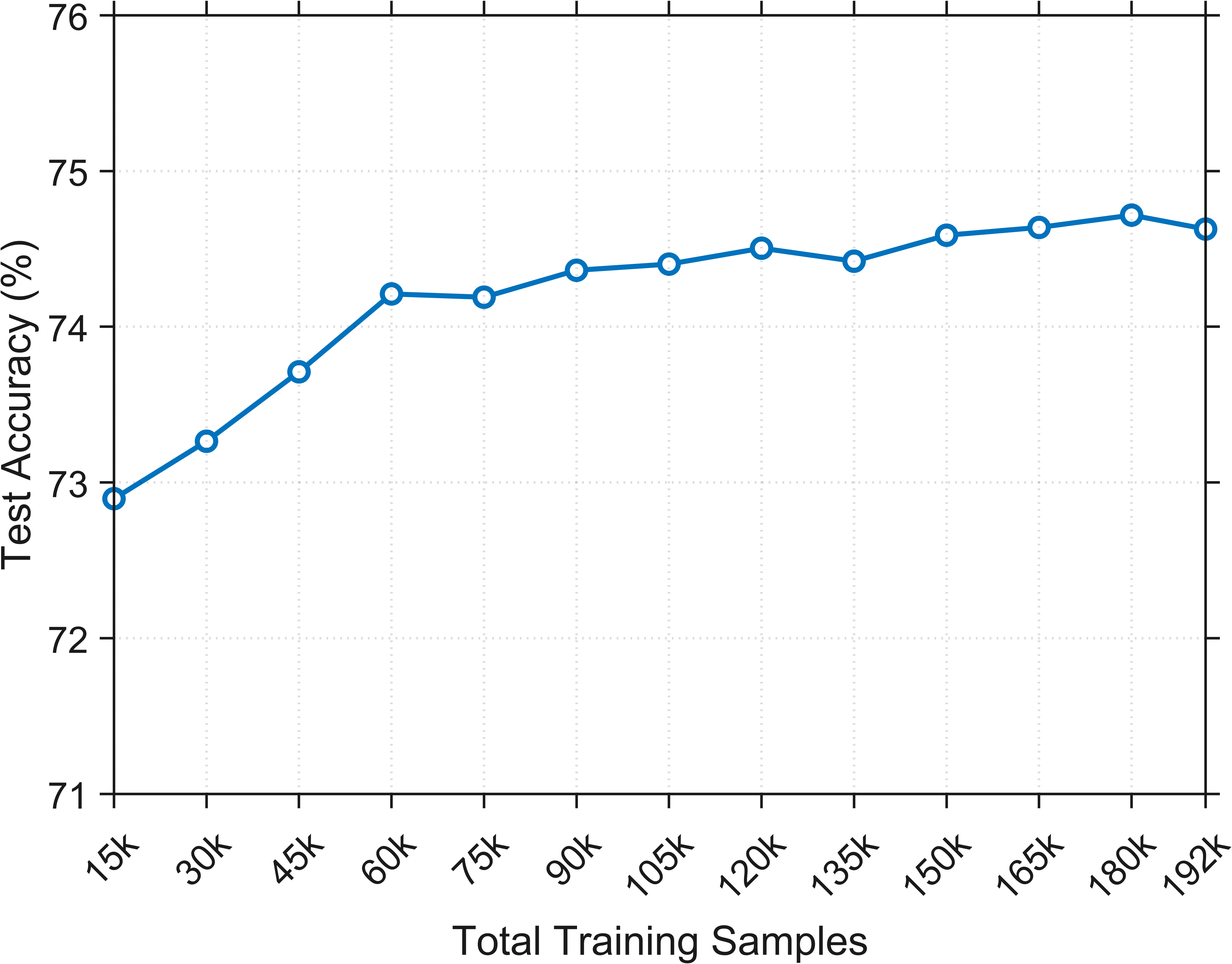}
        \vspace{-2mm}
        \centerline{\small (a)}
    \end{minipage}%
    \hfill%
    \begin{minipage}[t]{0.49\columnwidth}
        \centering
        \includegraphics[width=\linewidth]{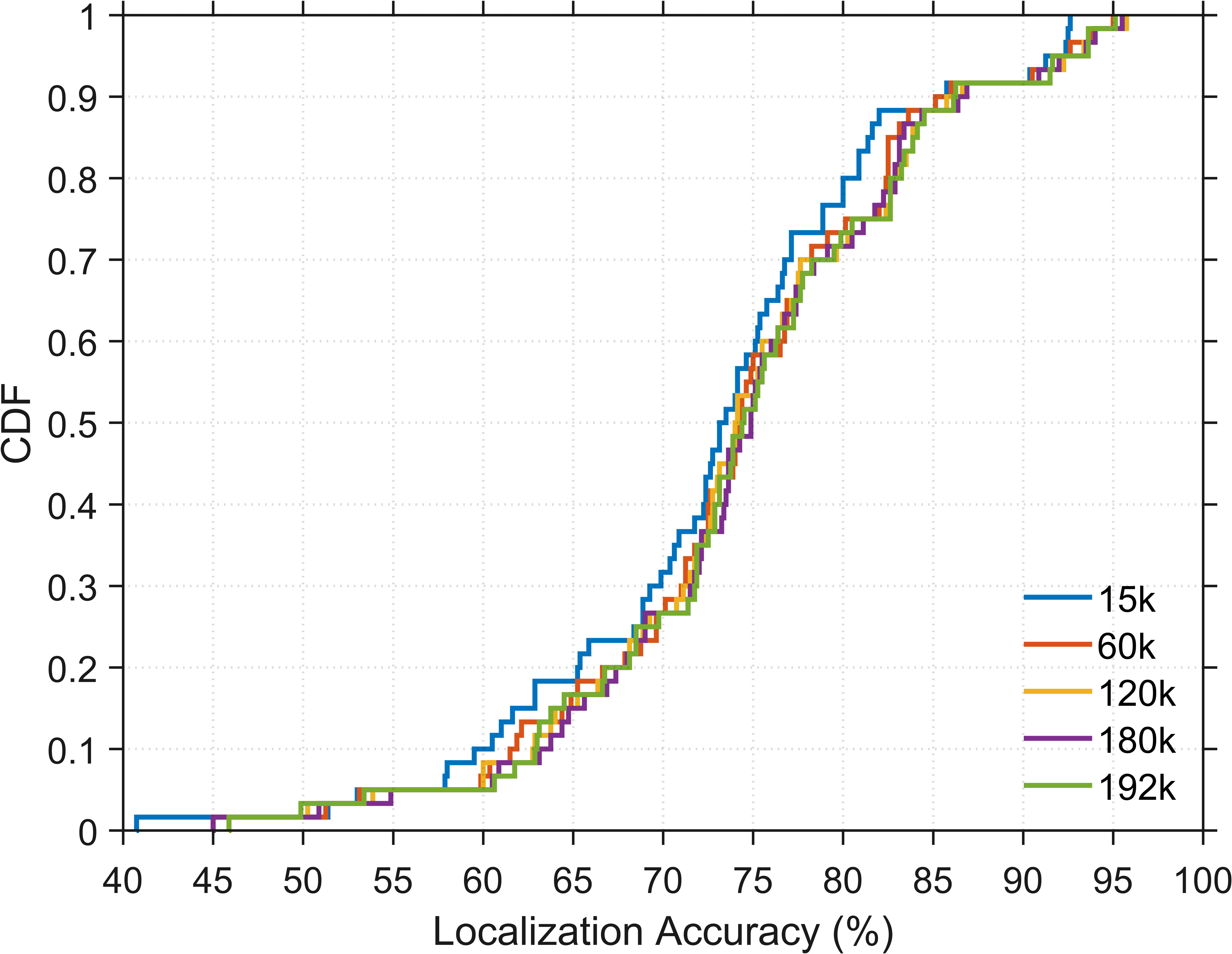}
        \vspace{-2mm}
        \centerline{\small (b)}
    \end{minipage}
    \vspace{-1mm}
    \caption{Impact of training dataset size on localization performance. 
    (a) Localization accuracy versus the total number of MBTS samples. 
    (b) CDF of localization accuracy under different training dataset sizes.}
    \label{fig:training_data_requirements}
\end{figure}

\begin{table}[t]
\centering
\caption{Accuracy gain versus retraining dataset size.}
\label{tab:training_data_gain}

\setlength{\tabcolsep}{4pt}
\begin{tabular}{cccc}
\toprule
\textbf{Training Set Size} &
\textbf{Samples} &
\textbf{Accuracy} &
\textbf{Gain per} \\
\textbf{Before $\rightarrow$ After} &
\textbf{Added} &
\textbf{Gain} &
\textbf{15k Samples} \\
\midrule
15k $\rightarrow$ 60k   & +45k  & +1.30 pp & +0.43 pp \\
60k $\rightarrow$ 120k  & +60k  & +0.30 pp & +0.08 pp \\
120k $\rightarrow$ 180k & +60k  & +0.22 pp & +0.06 pp \\
60k $\rightarrow$ 192k  & +132k & +0.42 pp & +0.05 pp \\
\bottomrule
\end{tabular}
\end{table}

Continuously accumulating MBTS samples for model retraining increases computational, storage, and data-management overhead, making it important to determine an appropriate training dataset size without unnecessary growth.

Fig.~\ref{fig:training_data_requirements} shows that localization accuracy increases from 72.9\% with 15k MBTS samples to 74.2\% with 60k samples, but remains within approximately 74.2--74.7\% as the dataset size increases further to 192k samples.
The CDFs in Fig.~\ref{fig:training_data_requirements}(b) show a similar trend: the distribution for 15k samples is clearly shifted toward lower accuracy, whereas those for 60k samples and above largely overlap.

Table~\ref{tab:training_data_gain} quantifies these diminishing returns.
Increasing the training dataset size from 15k to 60k yields an accuracy gain of 0.43 pp per additional 15k MBTS samples, whereas increasing it from 60k to 192k yields only 0.05 pp per additional 15k samples.
These results support maintaining a bounded training-data budget rather than continuously expanding the dataset.

\subsection{Dataset Update Strategy}
\label{subsec:model_update_strategy}

\begin{figure}[t]
    \centering
    \includegraphics[width=0.75\columnwidth]{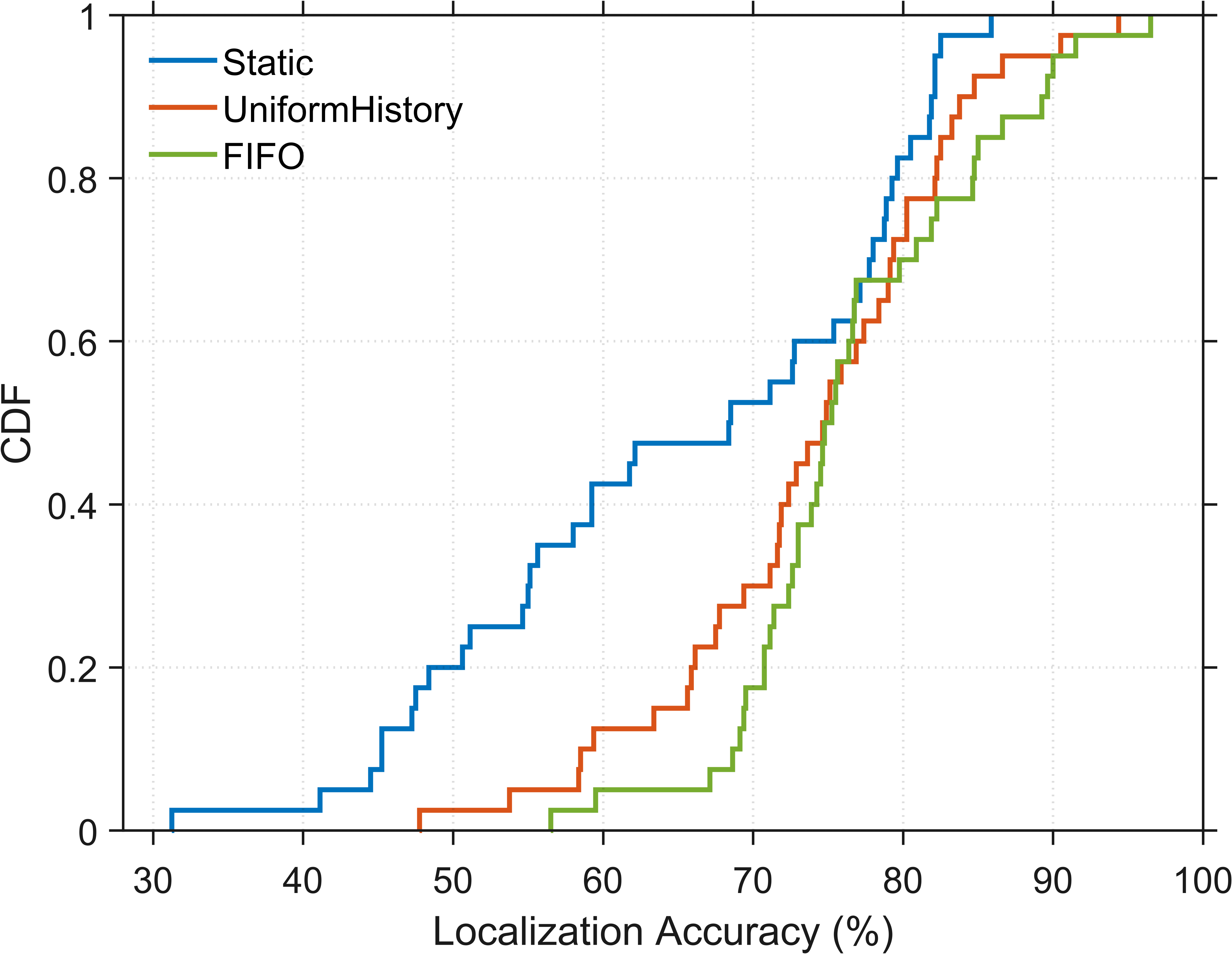}
    \caption{CDF of localization accuracy across location--day cases under different training-data update strategies.}
    \label{fig:update_strategy}
\end{figure}

\begin{table}[t]
\centering
\caption{Localization accuracy under different dataset update strategies.}
\label{tab:update_strategy}
\small
\begin{tabular}{lccccc}
\toprule
\textbf{Update Strategy} &
\textbf{Mean} &
\textbf{Std.} &
\textbf{P10} &
\textbf{P25} &
\textbf{Median} \\
\midrule
Static
& 65.12 & 14.82 & 45.25 & 52.88 & 68.44 \\
Uniform History
& 73.75 & 9.86 & 58.94 & 67.63 & 74.75 \\
FIFO
& \textbf{76.56}
& \textbf{8.38}
& \textbf{68.88}
& \textbf{71.25}
& \textbf{75.00} \\
\bottomrule
\end{tabular}
\end{table}

The diminishing returns from increasing the training dataset size motivate a fixed training-data budget, under which newly collected samples replace existing samples.
We consider three sample-replacement strategies: Static, Uniform History, and FIFO.
Static retains the initial training set, Uniform History samples uniformly from all samples collected up to the current day, and FIFO progressively replaces the oldest samples with newly collected ones.

Fig.~\ref{fig:update_strategy} shows the distribution of localization accuracy across location--day cases under the three update strategies, with the corresponding statistics summarized in Table~\ref{tab:update_strategy}.
Static achieves a mean accuracy of 65.12\% with the largest standard deviation of 14.82\%.
Uniform History improves the mean accuracy to 73.75\% and reduces the standard deviation to 9.86\%.
FIFO achieves the highest mean accuracy of 76.56\% and the lowest standard deviation of 8.38\%, indicating that prioritizing recent samples improves both localization accuracy and consistency across days and locations.

The advantage of FIFO is more pronounced in the lower tail of the accuracy distribution.
While the median accuracies of Uniform History and FIFO are similar at 74.75\% and 75.00\%, respectively, FIFO achieves substantially higher 25th- and 10th-percentile accuracies.
The improvement over Uniform History increases from 0.25 pp at the median to 3.62 pp at the 25th percentile and 9.94 pp at the 10th percentile.
This widening gap indicates that FIFO is particularly effective at mitigating low-accuracy cases.

Because all three strategies use the same fixed training-data budget, their performance differences arise from dataset composition rather than size.
Uniform History samples from the full measurement history, whereas FIFO prioritizes recent samples by progressively replacing older samples.
Together with the time variation observed in Sec.~\ref{subsec:temporal_variation}, these results show that prioritizing recent samples is more effective than uniformly sampling from the full history.

\subsection{Inference Repetition and Voting}
\label{subsec:repetition_localization}

\begin{figure}[t]
    \centering
    \begin{minipage}[t]{0.75\columnwidth}
        \centering
        \includegraphics[width=\linewidth]{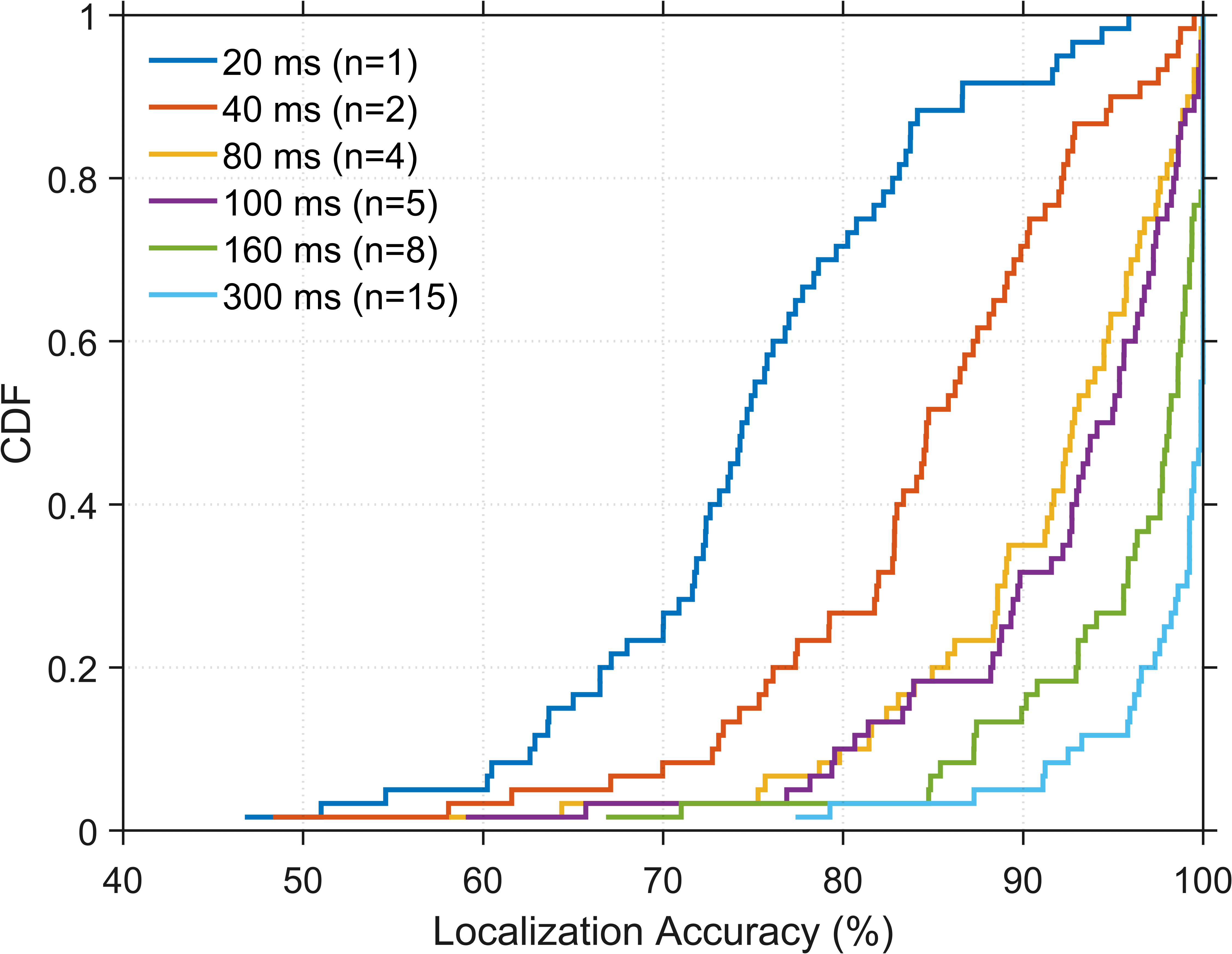}
        \centerline{\small (a)}
    \end{minipage}%
    \hfill%
    \begin{minipage}[t]{0.75\columnwidth}
        \centering
        \includegraphics[width=\linewidth]{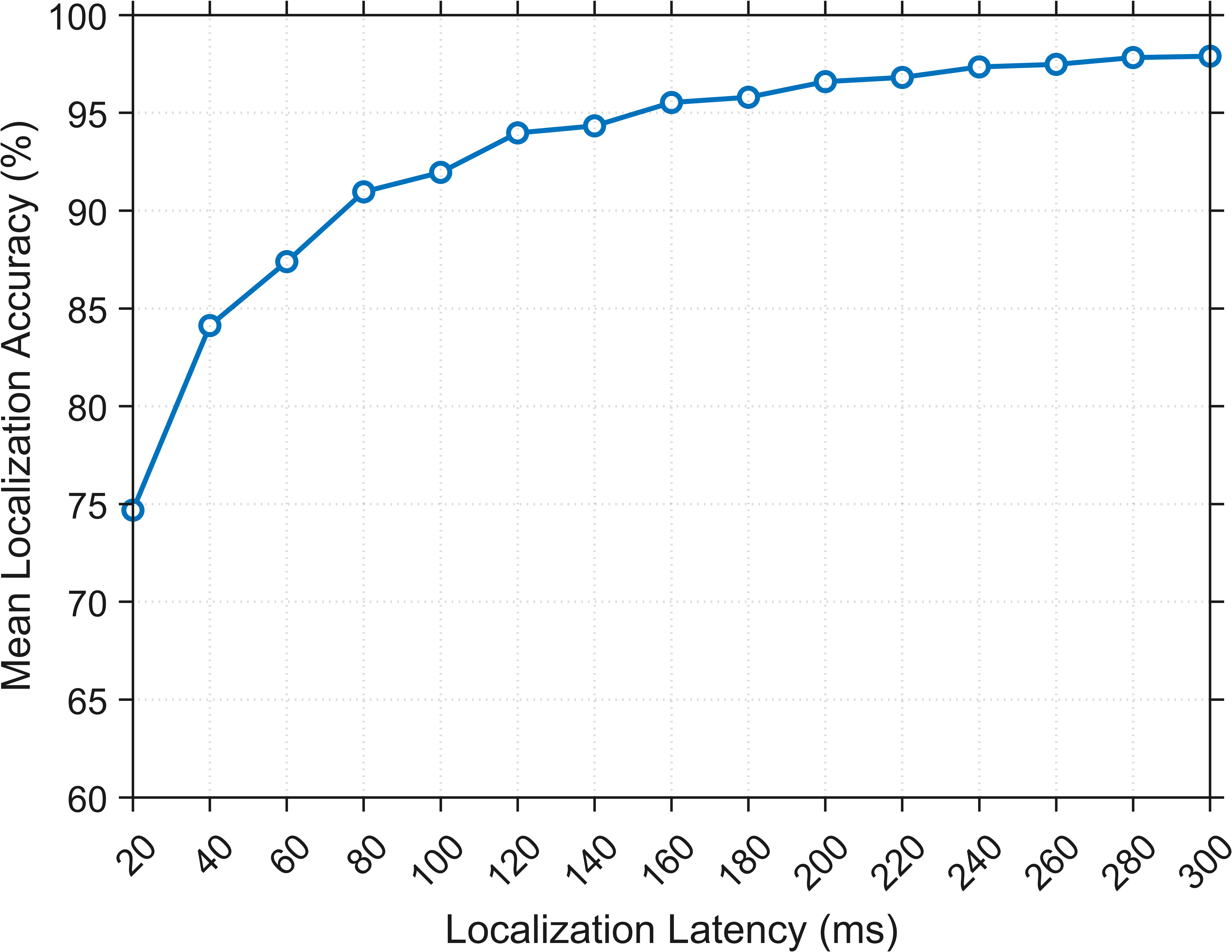}
        \centerline{\small (b)}
    \end{minipage}
    \caption{Impact of inference repetition and voting on localization accuracy and latency.
    (a) CDF of localization accuracy across location--day pairs under different repetition counts.
    (b) Localization accuracy versus localization latency.}
    \label{fig:repetition_localization}
\end{figure}

Individual MBTS measurements can be affected by short-term wireless variations and noise, making localization based on a single measurement susceptible to transient errors.
Aggregating multiple consecutive inferences mitigates the impact of such variations on the final localization decision.
For $n$ repeated inferences, let $\hat{y}_r$ denote the predicted location from the $r$-th inference and $p_{r,m}$ the predicted probability for location $m$.
The accumulated vote count and probability score for location $m$, denoted by $C_m(n)$ and $S_m(n)$, respectively, are given by
\begin{equation}
C_m(n)=\sum_{r=1}^{n}\mathbf{1}\left(\hat{y}_r=m\right),
\end{equation}
\begin{equation}
S_m(n)=\sum_{r=1}^{n}p_{r,m}.
\end{equation}

The final location is determined primarily by the vote count.
The set of locations receiving the maximum number of votes, denoted by $\mathcal{M}_n$, is defined as
\begin{equation}
\mathcal{M}_n
=
\underset{m}{\arg\max}\;C_m(n).
\label{voting}
\end{equation}
When multiple locations receive the same maximum vote count, the tie is resolved using the accumulated probability scores:
\begin{equation}
\hat{m}_n
=
\underset{m\in\mathcal{M}_n}{\arg\max}\;S_m(n).
\label{accumulation}
\end{equation}
Thus, vote-based aggregation suppresses inconsistent predictions from individual measurements, while the accumulated probability score resolves ties.

Fig.~\ref{fig:repetition_localization}(a) shows the CDF of localization accuracy across location--day pairs under different repetition counts.
As $n$ increases, aggregating more inference results shifts the distribution toward higher accuracy.
However, localization latency increases linearly with the number of repeated inferences.
Because consecutive MBTS measurements are obtained at approximately 20~ms intervals, corresponding to the SSB transmission period, aggregating $n$ inferences incurs approximately $20n$~ms of observation latency.

Fig.~\ref{fig:repetition_localization}(b) illustrates the resulting accuracy--latency tradeoff.
A single inference with 20~ms latency achieves approximately 74.6\% localization accuracy, which does not satisfy the 5G localization requirement considered in this work \cite{3gpp22104}.
Accuracy improves rapidly with the first few repetitions, reaching approximately 92.0\% at 100~ms.
Thus, increasing the latency from 20~ms to 100~ms yields an improvement of about 17 percentage points.
Further repetitions provide smaller gains, reaching approximately 95.5\% at 160~ms and approaching 98\% at 300~ms.
Extending the latency from 100~ms to 300~ms therefore provides only a modest additional improvement despite requiring an extra 200~ms.

To satisfy the 5G localization requirement considered in this work while limiting latency, we configure SC-DeepLoc to aggregate five consecutive inferences ($n=5$), achieving more than 90\% localization accuracy within approximately 100~ms \cite{3gpp22104}.
Further repetitions provide progressively smaller gains; therefore, we use $n=5$ throughout the subsequent field evaluation.

%% file: 6_Performance.tex
\section{Commercial Field Evaluation}
\label{sec:field_evaluation}

SC-DeepLoc is evaluated in an outdoor field environment using a commercial 5G NR network.
We implement an SC-DeepLoc prototype on a real-time testbed and conduct localization experiments using signals transmitted by a commercial gNB.
MBTS measurements are collected from a single gNB and processed online to generate location estimates under outdoor wireless conditions.

\subsection{SC-DeepLoc Prototype and Field Measurement Setup}
\label{subsec:prototype_setup}

\begin{figure}[t]
    \centering
    \includegraphics[width=\columnwidth]{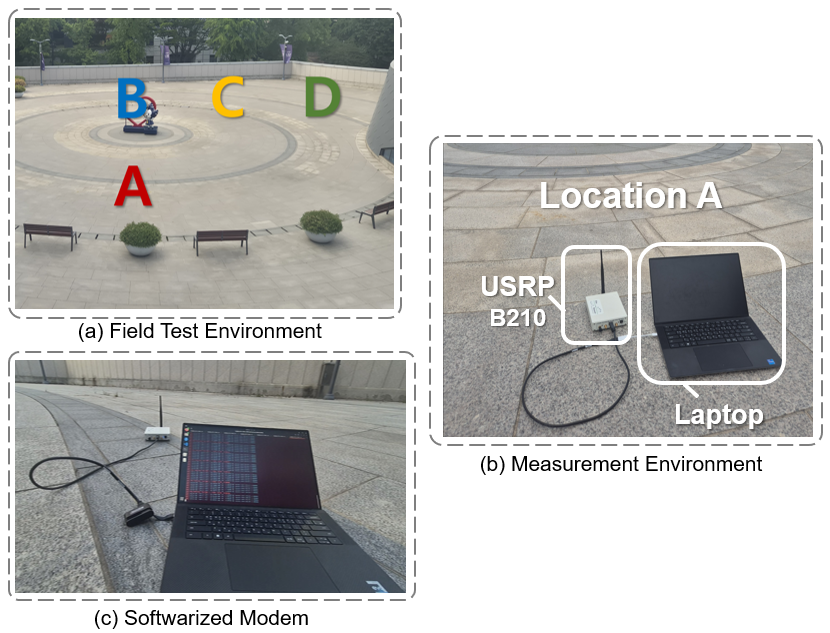}
    \caption{SC-DeepLoc prototype and field measurement setup.}
    \label{fig:measurement_setup}
\end{figure}

SC-DeepLoc performs localization using signals from a commercial LGU+ gNB.
Fig.~\ref{fig:measurement_setup} illustrates the field environment and prototype setup. 
The RSNs collect MBTS measurements at the four reference locations, denoted by A--D, all served by the LGU+ gNB. 
Each RSN and the UE are implemented using a USRP B210 connected to a Linux-based laptop. 
The USRP B210 captures the gNB signal samples, while the softwarized modem running on the Linux-based laptop performs beam-wise TOA estimation and MBTS generation following the procedure described in Sec.~\ref{subsec:mbts_construction}.

Table~\ref{tab:measurement_setup} summarizes the radio and measurement parameters.
The RSNs and UE use $N_{\mathrm{FFT}}=1024$, $f_{\mathrm{SCS}}=30$~kHz, and a sampling rate of 30.72~MHz. 
The LGU+ gNB uses 7 beams and transmits 7 SSBs at a center frequency of 3.45072~GHz. 
Across the experimental area, the average reference signal received power (RSRP) and signal-to-noise ratio (SNR) are approximately $-65$~dBm and 25~dB, respectively. 
The RSNs repeatedly collect MBTS measurements at the same reference locations over sessions separated in time to capture time variations in the wireless channel.

\begin{table}[t]
\centering
\caption{Radio and measurement parameters.}
\label{tab:measurement_setup}
\begin{tabular}{lc}
\toprule
\textbf{Parameter} & \textbf{Value} \\
\midrule
Center frequency & 3.45072 GHz \\
Subcarrier spacing & 30 kHz \\
FFT size & 1024 \\
Sampling rate & 30.72 MHz \\
Number of SSBs & 7 \\
Average RSRP / SNR & -65 dBm, 25 dB \\
\bottomrule
\end{tabular}
\end{table}

\subsection{SC-DeepLoc Configuration}
\label{subsec:evaluation_methodology}

\begin{table}[t]
\centering
\caption{SC-DeepLoc configuration.}
\label{tab:field_evaluation}
\begin{tabular}{lc}
\toprule
\textbf{Parameter} & \textbf{Value} \\
\midrule
Initial datasets & 10 \\
Training-data budget & 160,000 \\
Update policy & FIFO \\
Number of inference repetitions & 5 \\
\bottomrule
\end{tabular}
\end{table}

To train the initial DNN-based classifier, we construct the initial training database using ten datasets, each collected on a different day.
Each dataset contains 4,000 MBTS samples from each of the four reference locations, corresponding to 16,000 samples per dataset and 160,000 training samples in total.
Because the training database is maintained using the FIFO update policy, the training-data budget remains fixed, and the database size remains constant throughout the field evaluation.
On each evaluation day, 16,000 newly collected MBTS samples are incorporated into the training database, while the oldest dataset is removed, thereby replacing 10\% of the samples in the database.

After retraining the model using the updated training database, the UE performs online localization using the trained model.
Each location estimate is obtained by aggregating the results of 5 consecutive MBTS-based inferences using the repetition and voting method described in Sec.~\ref{subsec:repetition_localization}. 
As each MBTS acquisition and DNN inference cycle takes approximately 20~ms, the final location estimate is obtained within approximately 100~ms.
At each reference location, the UE obtains $N_{\mathrm{estimates}} = 100$ consecutive location estimates, corresponding to 500 MBTS measurements per reference location.
We then calculate the localization accuracy at each reference location as
$\frac{N_{\mathrm{correct}}}{N_{\mathrm{estimates}}} \times 100\%$,

where $N_{\mathrm{correct}}$ denotes the number of estimates that match the ground-truth reference location.

\subsection{Case Analysis of Location Estimates}
\label{subsec:overall_performance}

\begin{figure}[t]
    \centering
    \includegraphics[width=0.9\columnwidth]{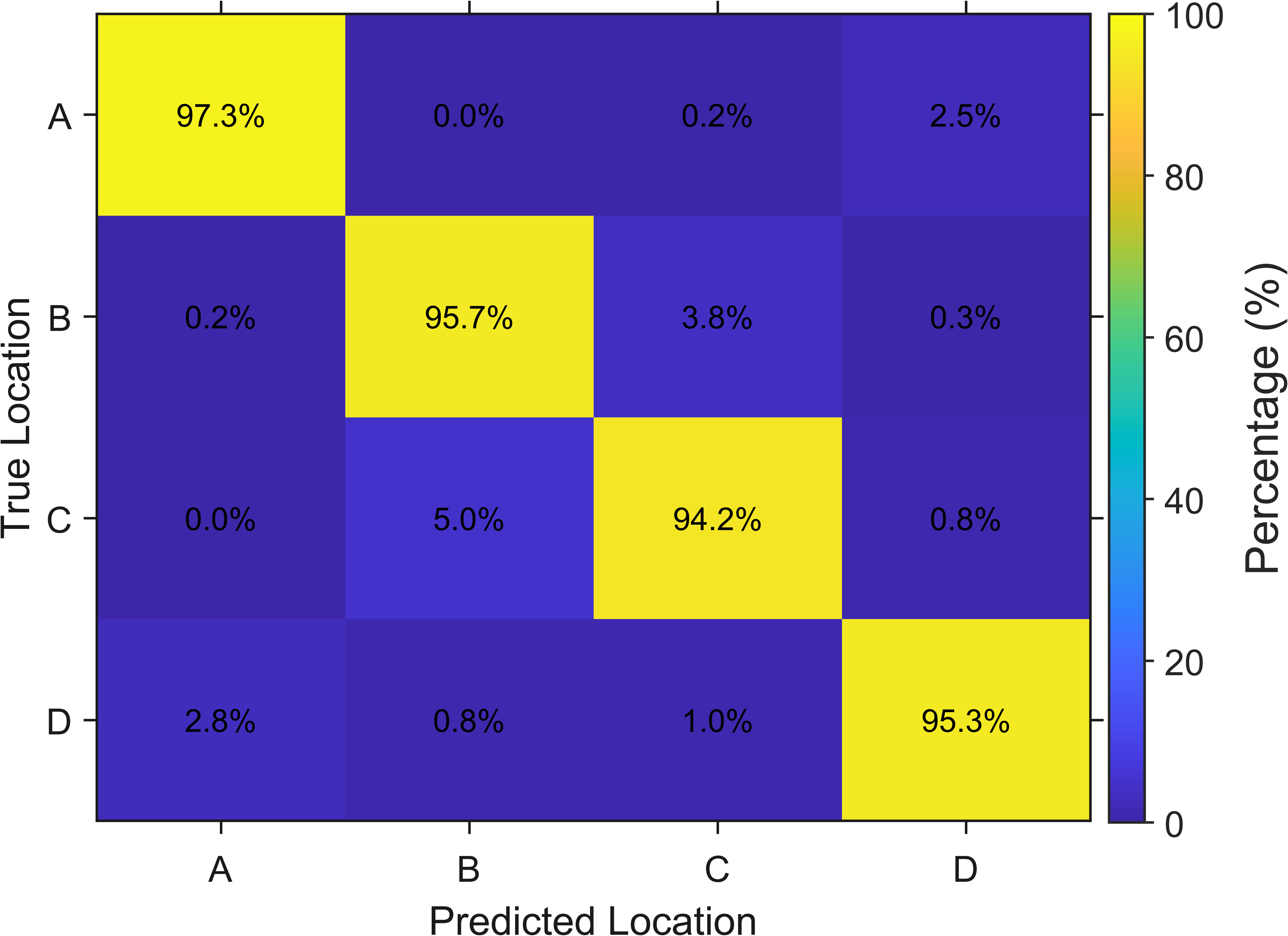}
    \caption{Confusion matrix of SC-DeepLoc under online field operation across the four reference locations.}
    \label{fig:field_confusion_matrix}
\end{figure}

Fig.~\ref{fig:field_confusion_matrix} shows the confusion matrix of the localization results from the field evaluation, summarizing the distribution of location estimates.
SC-DeepLoc achieves localization accuracies of 97.3\%, 95.7\%, 94.2\%, and 95.3\% at Locations A--D, respectively, yielding an average accuracy of 95.63\% across the four reference locations.
Localization accuracy remains above 94\% at every location, with only a 3.1 pp difference between the highest and lowest accuracies.
These results show that SC-DeepLoc consistently provides accurate location estimates with a low error rate.

The confusion matrix also shows that the remaining estimation errors are concentrated in a small number of location pairs.
The largest confusion occurs between Locations B and C, where 5.0\% of the estimates at Location C are classified as B and 3.8\% of those at Location B are classified as C.
Confusion is also observed between Locations A and D, with misclassification rates of 2.5\% and 2.8\% in the two directions, respectively.
All other off-diagonal entries remain at or below 1.0\%, indicating that confusion among the remaining location pairs is rare.

\subsection{Multi-Day Localization Accuracy}
\label{subsec:multiday_performance}

\begin{figure}[t]
\centering
\includegraphics[width=\columnwidth]
{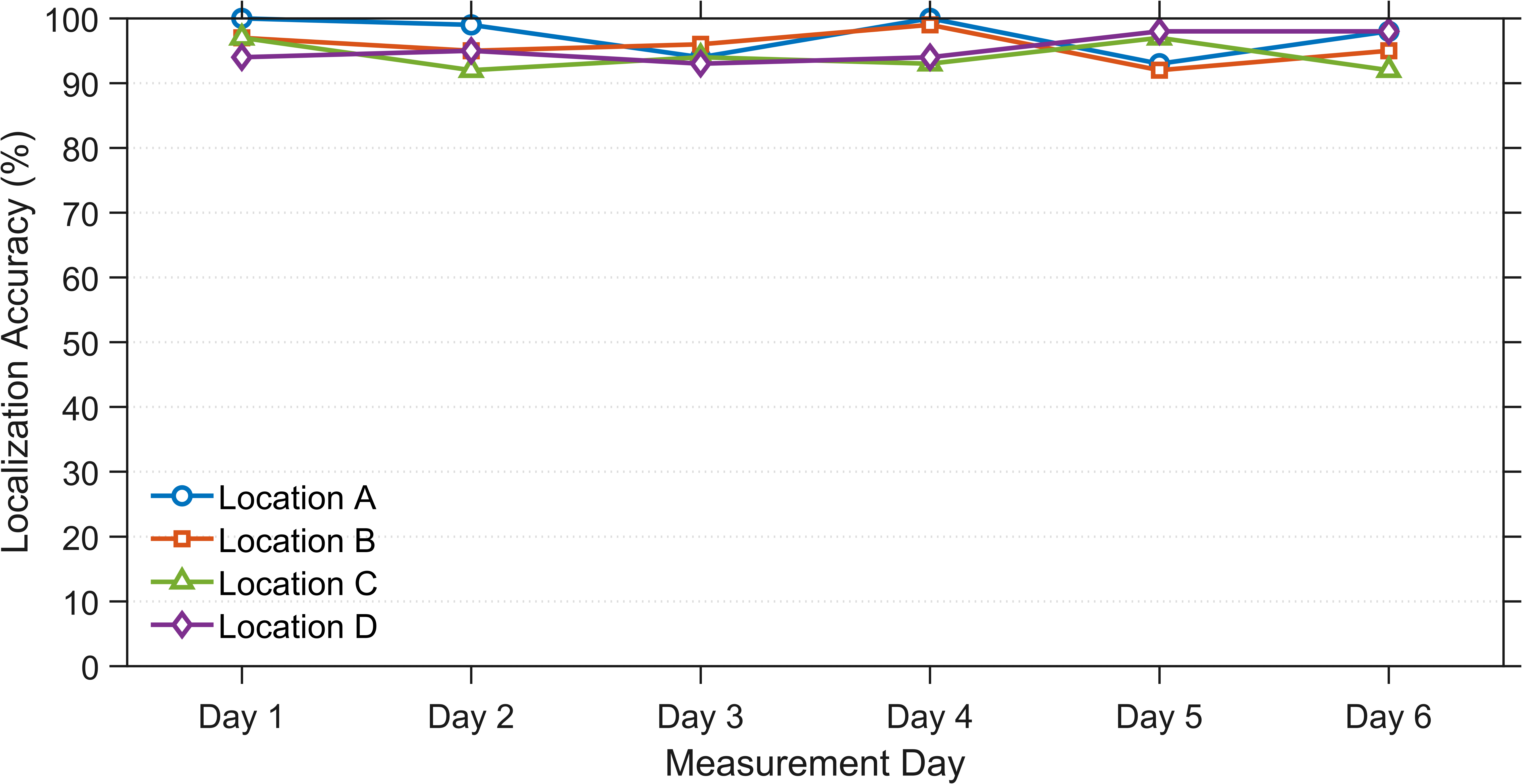}
\caption{Localization accuracy of SC-DeepLoc over six consecutive days.}
\label{fig:multiday_performance}
\end{figure}

Fig.~\ref{fig:multiday_performance} shows the localization accuracy of SC-DeepLoc over six consecutive days at the four reference locations.
Although the accuracy varies across both days and locations, it remains consistently high, ranging from 92\% to 100\% across all location--day combinations.
Location A achieves 93--100\% accuracy, Location B 92--99\%, Location C 92--97\%, and Location D 93--98\%.
Across the six days, SC-DeepLoc maintains at least 92\% localization accuracy for every location--day combination, indicating that the online localization performance remains stable under time-varying field conditions.
These results show that the model update in SC-DeepLoc effectively addresses time variations in MBTS measurements.

The results also show that day-to-day fluctuations in accuracy are location-dependent rather than concentrated on a particular day.
Locations A and B reach their minimum accuracy on Day~5, whereas Location C reaches its minimum on Days~2 and~6 and Location D on Day~3.
Despite these variations, none of the four reference locations exhibits a persistent downward trend throughout the six-day evaluation period.

\subsection{Adaptivity to a New Reference Location}
\label{subsec:new_location}

\begin{figure}[t]
    \centering
    \includegraphics[width=\columnwidth]
    {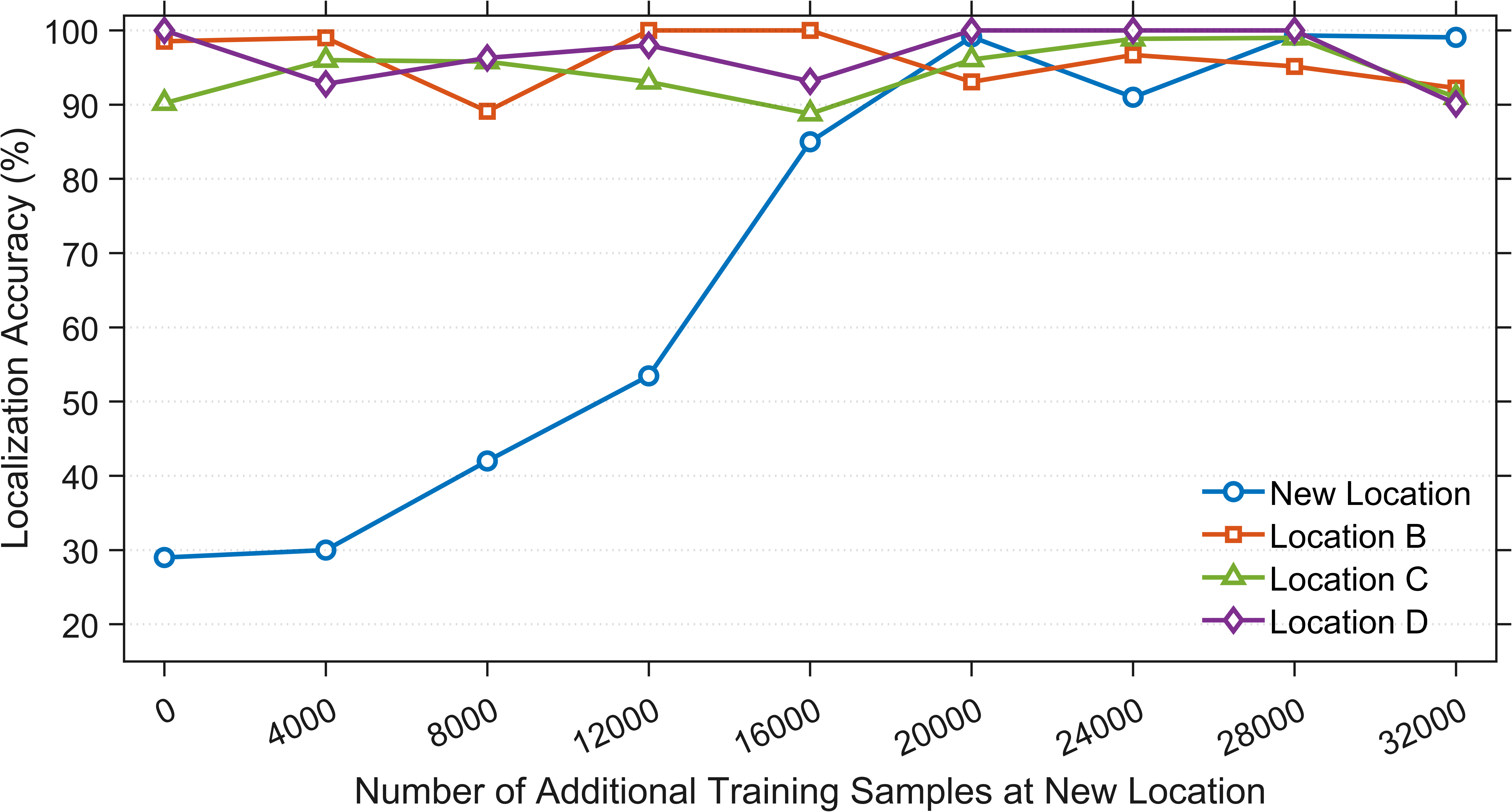}
    \caption{Localization accuracy versus the number of training samples for a new location.}
    \label{fig:new_location_adaptation}
\end{figure}

Some localization scenarios with an expanded service area may require additional reference locations.
To evaluate SC-DeepLoc in such scenarios, we consider Locations B--D as the original reference locations of SC-DeepLoc and Location A as a newly introduced reference location.
An RSN newly deployed at Location A collects MBTS measurements, and the MRS progressively adds the resulting samples to the training database, while the training samples for Locations B--D remain unchanged.

Fig.~\ref{fig:new_location_adaptation} shows the localization accuracy as the number of training samples from Location A increases.
Without training samples from Location A, its localization accuracy is approximately 28\%.
The accuracy remains below 55\% with up to 12,000 samples, but increases substantially to approximately 85\% with 16,000 samples and 96\% with 20,000 samples.
With additional training samples, the accuracy remains above 90\% and eventually reaches 100\% with 32,000 samples.

The results also show that the localization accuracy at Locations B--D remains high throughout the adaptation process.
Locations B--D generally maintain 90\% or higher accuracy as training samples from Location A are added.
The accuracy improvement at the newly added location therefore does not result in a comparable degradation in localization performance at the existing locations.
This evaluation demonstrates that SC-DeepLoc can extend its localization coverage by incorporating MBTS samples from a new location and updating the trained model through online learning.

%% file: 7_Conclusion.tex
\section{Conclusions}

In this paper, we presented SC-DeepLoc, a single-cell localization system that exploits the multi-beam structure of commercial 5G NR networks using MBTS, thereby eliminating the need for multiple neighboring gNBs and inter-cell synchronization required by conventional approaches.
We further developed a DNN-based classifier using MBTS, along with practical mechanisms for maintaining accuracy under time-varying wireless conditions, including periodic retraining with recent MBTS samples, FIFO-based prioritization of recent samples under a fixed data budget, and repeated inference and voting to mitigate short-term measurement variability.
Field evaluation with a real-time softwarized modem shows an average localization accuracy of 95.63\% across four reference locations, with accuracy ranging from 92\% to 100\% across all location--day combinations over a six-day campaign.
These results demonstrate that multi-beam transmissions in existing commercial 5G networks carry sufficient location-discriminative timing information for practical single-cell localization without relying on neighboring gNBs or inter-cell synchronization.